\documentclass[11pt]{article} 
\usepackage{mystyle-new}
\usepackage{authblk}
\usepackage{bm}
\usepackage[T1]{fontenc}
\usepackage{mathtools}
\usepackage{epsfig,amsmath,amssymb} 
\usepackage{hyperref}
\usepackage{color}
\usepackage{graphicx}
\usepackage{subcaption}
\usepackage{orcidlink}
\usepackage{xspace}
\usepackage{cprotect}
\usepackage{wrapfig}
\usepackage{cancel}
\usepackage[normalem]{ulem}
\definecolor{red}{rgb}{1,0,0}
\def\lesssim{\ \hbox{\raise 2pt \hbox{$<$} \kern -13pt
                     \lower 3pt \hbox{$\sim$}}\ }
\def\greatersim{\ \hbox{\raise 2pt \hbox{$>$} \kern -13pt
                     \lower 3pt \hbox{$\sim$}}\ }

\def\lsim{\mathrel{\rlap{\lower4pt\hbox{\hskip1pt$\sim$}}
    \raise1pt\hbox{$<$}}}                
\def\gsim{\mathrel{\rlap{\lower4pt\hbox{\hskip1pt$\sim$}}
    \raise1pt\hbox{$>$}}}                

\def\desepsf(#1 width #2){\epsfxsize=#2 \epsfbox{#1}}
\def\kt{\ensuremath{k_{\rm T}}}

\def\PZ{\ensuremath{Z}}

\def\qt{\ensuremath{q_{\rm T}}}

\def\sqrts{\ensuremath{\sqrt{s}}}

\def\updfevolv{{\sc uPDFevolv}}

\newcommand{\alphas}{\ensuremath{\alpha_\mathrm{s}}}

\newcommand{\asmz}{\ensuremath{\alphas(m_{\PZ})}}

\newcommand{\PB}{PB}

\newcommand{\apfel}{{\sc Apfel}}
\newcommand{\xfitter}{{\sc xFitter}}

\def\pdfisr{{\scshape{Pdf2Isr}}\xspace}
\def\ffFsr{{\scshape{Ff2Fsr}}\xspace}

\newcommand{\as}{\ensuremath{\alpha_s}}

\newcommand{\GeV}{\text{GeV}}

\newcommand{\todo}[1]{{\color{red}[\textbf{TODO:} #1]}}
\newcommand{\figbox}[2]{\IfFileExists{#1}{\includegraphics[width=#2]{#1}}{%
  \fbox{\parbox[c][3.2cm][c]{#2}{\centering\todo{missing figure #1}}}}}

\usepackage{amsmath,bm}
\usepackage{lineno}

\usepackage{cite,./mcite}
\usepackage{tikz}
\usepackage[symbol]{footmisc}

\newcommand{\ccfm}{Ciafaloni:1987ur,Catani:1989yc,Catani:1989sg,Marchesini:1994wr}

\newcommand{\dglap}{Gribov:1972ri,Lipatov:1974qm,Altarelli:1977zs,Dokshitzer:1977sg}

\providecommand{\DOI}[1]{\href{http://dx.doi.org/#1}}

\begin{document}

\title{Timelike evolution in the Parton Branching method:\\
       collinear and TMD fragmentation functions}
\author[1,2]{H.~ Abdolmaleki\thanks{Abdolmaleki@ipm.ir}\orcidlink{0000-0002-2017-7706}}
\affil[1]{Department of Physics, Malayer University, Malayer, Iran}
\affil[2]{School of Particles and Accelerators, Institute for Research in Fundamental Sciences (IPM),
 Tehran, Iran}
 \author[3]{M.~Ahmed~Rashad} 
\affil[3]{Center for High Energy Physics (CHEP-FU), Fayoum university, El-Fayoum, Egypt}
\author[4,5]{H.~Jung\thanks{hannes.jung@cern.ch}\orcidlink{0000-0002-2964-9845}}
\affil[4]{University of Antwerp, Antwerp, Belgium}
\affil[5]{II. Institut f\"ur Theoretische Physik, Universit\"at Hamburg,  Hamburg, Germany}
\author[6]{M.~Mendizabal\thanks{mikel.mendizabal.morentin@desy.de}\orcidlink{0000-0002-6506-5177}}
\affil[6]{Deutsches Elektronen-Synchrotron DESY, Germany}

\date{Draft of \today}
\maketitle

\begin{abstract}
We derive the timelike (fragmentation) counterpart of the Parton Branching (\PB ) method
for the DGLAP evolution equations at leading and next-to-leading order (LO, NLO).
As in the spacelike case, the virtual and non-resolvable contributions are expressed
through the real-emission kernels with the help of the momentum sum rule, which has the
same form for timelike and spacelike kernels; in the timelike case no interchange of
indices is needed. The Sudakov form factor is built from the daughters of the evolving
parton, and the branching chain runs from the hadron towards the initiating parton.
For angular-ordered timelike branchings the transverse momentum of the emission is
$\qt = z(1-z)\mu'$. The collinear \PB\ solution, including the heavy-flavour matching
conditions at NLO, agrees with \apfel.

As a first application we determine collinear pion fragmentation functions in a fit to
$e^+e^-$ data with \xfitter, and we present the corresponding \PB\ transverse momentum
dependent (TMD) fragmentation functions.

\end{abstract}


\section{Introduction}\label{sec:intro}

The Parton Branching (\PB ) method~\cite{Hautmann:2017fcj,Hautmann:2017xtx} provides a
Monte Carlo solution of the DGLAP evolution equations~\cite{\dglap} using real resolvable splittings, where at every splitting the transverse momentum of the parton is determined. Thus, in addition to the longitudinal structure, the PB method simultaneously determines the transverse momentum structure of the hadron. It has so far been
used to determine collinear and TMD parton densities from fits to
measurements~\cite{Martinez:2018jxt,MoralFigueroa:2025cev}. While collinear and TMD parton densities, $f_{a}^{H}(x, \mu^2)$, describe the probability of finding a parton $a$ inside hadron $H$ with momentum fraction $x$ at a scale $\mu$. Fragmentation functions (FFs) $D_a^H(x,\mu^2)$ describe how a parton $a$
produced at a hard scale $\mu$ turns into a hadron $H$ carrying the momentum fraction $x$.

In this work we present for the first time the timelike evolution, and a first extraction of the collinear and transverse momentum dependent fragmentation functions of the Pion with the PB method at leading order (LO) and next-to-leading (NLO) in QCD. A key ingredient for the timelike evolution and the determination of the PB FF is the heavy-flavour matching, where at NLO the heavy-flavour FFs are non zero at the heavy quark threshold (this effect is also present in spacelike evolution but appears at NNLO). The implementation of the heavy-quark matching paves the road for NLO parton showers, where the heavy quark matching can play a significant role in final state radiation.  The implementation of the timelike evolution in \updfevolv\ (version 2.6.0), including the
heavy-flavour matching at NLO, is documented in Ref.~\cite{Jung:2026aa}, where the
formalism is summarised and the collinear evolution is benchmarked against
\apfel~\cite{Bertone:2017gds,Bertone:2013vaa}.

In this paper we give the derivation of the timelike \PB\ evolution equation from the
DGLAP equation and the momentum sum rule (Sec.~\ref{sec:timelike-pb}), derive the
relation between the evolution scale and the transverse momentum for angular-ordered
timelike branchings (Sec.~\ref{sec:tmd-kinematics}), show the effect of the heavy-flavour
matching, and apply the method in a first determination of collinear pion FFs with
\xfitter~\cite{Alekhin:2014irh} (Sec.~\ref{sec:fit}). From the fitted FFs we obtain \PB\
TMD fragmentation functions (Sec.~\ref{sec:tmdff}).

The main motivation is to provide TMD fragmentation functions which can serve as a
benchmark for a final-state parton shower consistent with collinear FFs, in analogy to
\pdfisr~\cite{Jung:2025mtd} for the initial state -- a future \ffFsr.

\section{Spacelike and timelike evolution: notation}\label{sec:timelike-evolution}

We follow the notation of Ref.~\cite{Jung:2026aa}; for a general overview see
Refs.~\cite{Altarelli:1981ax,Ellis:1991qj}.
A parton density (PDF) is denoted by $f_a(x,\mu^2)$ and  $D_a^H(x,\mu^2)$ is a fragmentation function (FF)  of parton $a$ into a hadron $H$.
The singlet distributions are
$f_\Sigma=\sum_{r=1}^{n_f}(f_{q_r}+f_{\bar q_r})$, $D_\Sigma^H=\sum_{r=1}^{n_f}(D_{q_r}^H+D_{\bar q_r}^H)$.

For spacelike ($P^S_{ab}$) and timelike ($P^T_{ab}$) kernels alike, $P_{ab}(z)$ is the kernel of the branching
\begin{equation}
 b \longrightarrow a\;(+\,c),
\label{eq:branching-convention}
\end{equation}
with $z$ the momentum fraction of the daughter $a$ relative to the parent $b$
(Ref.~\cite{Furmanski:1980cm} uses the reversed labelling for timelike kernels).

\subsection{Evolution equations}

The two cases differ in which index is summed: the PDF of $a$ is fed by all \emph{parents} $b$, whereas the FF of the 
initiating parton $b$ is fed by all its \emph{daughters} $a$,
\begin{eqnarray}
 \frac{\partial f_a(x,\mu^2)}{\partial\ln\mu^2}
 &=& \frac{\alpha_s(\mu^2)}{2\pi}\sum_b \left[P^S_{ab}\otimes f_b\right](x,\mu^2)\quad\text{(spacelike)},
\label{eq:spacelike-dglap}\\
 \frac{\partial D_b^H(x,\mu^2)}{\partial\ln\mu^2}
 &=& \frac{\alpha_s(\mu^2)}{2\pi}\sum_a \left[P^T_{ab}\otimes D_a^H\right](x,\mu^2)\quad\text{(timelike)}.
\label{eq:timelike-dglap-branching}
\end{eqnarray}
with $[A\otimes B](x)\equiv\int_x^1\frac{dz}{z}A(z)B(x/z)$.

In the singlet basis, $\boldsymbol f=(f_\Sigma,f_g)^T$ and $\boldsymbol D^H=(D_\Sigma^H,D_g^H)^T$, we write:
\begin{eqnarray}
 \frac{\partial\boldsymbol f}{\partial\ln\mu^2}
 &=& \frac{\alpha_s}{2\pi}
 \begin{pmatrix} P^S_{qq} & 2n_f P^S_{qg}\\ P^S_{gq} & P^S_{gg} \end{pmatrix}\!\otimes\boldsymbol f,
\label{eq:spacelike-singlet}\\
 \frac{\partial\boldsymbol D^H}{\partial\ln\mu^2}
 &=& \frac{\alpha_s}{2\pi}
 \begin{pmatrix} P^T_{qq} & 2n_f P^T_{gq}\\ P^T_{qg} & P^T_{gg} \end{pmatrix}\!\otimes\boldsymbol D^H .
\label{eq:timelike-singlet}
\end{eqnarray}

At LO the Gribov--Lipatov relation~\cite{Gribov:1972ri,Lipatov:1974qm} states $P^{T,(0)}_{ab}=P^{S,(0)}_{ab}$ for the same branching,
so that the off-diagonal structure of the two evolution matrices is transposed; the factors $2n_f$ arise from summing over quarks and antiquarks.
A gluon-only input therefore feeds the quark FF through the $1/z$-enhanced $q\to g$ kernel, 
$P^{T,(0)}_{gq}=C_F[1+(1-z)^2]/z$, but the quark PDF through the finite $g\to q$ kernel, $P^{S,(0)}_{qg}=T_R[z^2+(1-z)^2]$.
Beyond LO the timelike kernels differ from the spacelike ones and must be used 
independently~\cite{Curci:1980uw,Furmanski:1980cm,Floratos:1981hs,Stratmann:1996hn,Mitov:2006ic}.

\subsection{Momentum sum rule}\label{sec:momentum-sum-rules}

Momentum conservation gives for spacelike and timelike cases the
same condition on the kernels. 

Momentum conservation in the incoming hadron for PDFs,
$\frac{d}{d\ln\mu^2}\int_0^1dx\,x\left[f_\Sigma+f_g\right]=0$, and energy conservation
for every initiating parton $a$ for FFs, $\sum_H\int_0^1dx\,x\,D_a^H(x,\mu^2)=1$
(summed over all hadron species $H$), lead to the same condition on the kernels,
\begin{equation}
\int_0^1 dz\,z\left[P_{qq}(z)+P_{gq}(z)\right]=0 ,
\qquad
\int_0^1 dz\,z\left[2n_f\,P_{qg}(z)+P_{gg}(z)\right]=0 ,
\label{eq:timelike-kernel-sum-rule}
\end{equation}
valid order by order in \alphas\ for the spacelike and for the timelike kernels. In the
branching notation of Eq.~\eqref{eq:branching-convention} they express that the momentum
fractions of all possible daughters add up to that of the parent. Beyond LO the sum over
daughters includes the $q\to\bar q$ and the pure-singlet $q_r\to q_s,\bar q_s$ channels,
i.e.\ $P_{qq}$ in Eq.~\eqref{eq:timelike-kernel-sum-rule} stands for the full quark--quark
singlet kernel.

\section{Timelike evolution in the parton branching method}\label{sec:timelike-pb}

For the parton-branching construction it is convenient to introduce
momentum-weighted FFs,
\begin{equation}
 \widetilde D_a^H(x,\mu^2)\equiv xD_a^H(x,\mu^2).
\label{eq:momentum-weighted-ff}
\end{equation}
With the convention of Eq.~\eqref{eq:branching-convention}, the timelike evolution
equation~\eqref{eq:timelike-dglap-branching} for the momentum-weighted FF of the
initiating parton $b$ reads
\begin{equation}
\frac{\partial\widetilde D^{H}_{b}(x,\mu^{2})}{\partial\ln\mu^{2}}
 = \sum_{a}\int_{x}^{1}dz\,P_{ab}(\alphas, z)\,\widetilde D^{H}_{a}\left(\frac{x}{z}, \mu^{2}\right),
\label{eq:timelike-mw-dglap}
\end{equation}
where $P_{ab}(\alphas,z)=\sum_{n\ge1}\left(\alphas/2\pi\right)^{n}P^{T,(n-1)}_{ab}(z)$ includes
the coupling. In the following derivation we drop the superscript $T$.

\subsection{Derivation of the PB evolution equation}\label{sec:pb-derivation}
We follow the derivation for the spacelike case in Ref.~\cite{Hautmann:2017xtx} and decompose
the splitting functions as
\begin{equation}\label{eq:splitting_function}
P_{ab}(\alphas,z) = B_{ab}(\alphas)\,\delta(1-z) + K_{ab}(\alphas)\,\frac{1}{(1-z)_{+}} + R_{ab}(\alphas, z),
\end{equation}
where $B_{ab}$ and $K_{ab}$ are diagonal in flavour,
\begin{equation}
B_{ab}(\alphas) = b_{a}(\alphas)\,\delta_{ab}, \qquad K_{ab}(\alphas) = k_{a}(\alphas)\,\delta_{ab},
\end{equation}
and $R_{ab}$ contains no $\delta(1-z)$ or $1/(1-z)$ terms. The plus-prescription is defined by
\begin{equation}
\int_0^1 dz\,\frac{\varphi(z)}{(1-z)_+} = \int_0^1 dz\,\frac{\varphi(z)-\varphi(1)}{1-z} .
\label{eq:plus-prescription}
\end{equation}
The real-emission integrals are evaluated with an upper limit $1-\epsilon$
($\epsilon=10^{-6}$ in \updfevolv); terms of ${\cal O}(\epsilon)$ are neglected and the collinear
distributions are independent of $\epsilon$.
Using Eq.~\eqref{eq:plus-prescription}, the $K_{ab}$ term becomes
\begin{equation}
\begin{split}
\sum_a\int_x^1 dz\,\frac{K_{ab}(\alphas)}{(1-z)_+}\,\widetilde D^{H}_{a}\left(\frac{x}{z},\mu^2\right)
= {}&\sum_a\int_x^{1-\epsilon} dz\,\frac{K_{ab}(\alphas)}{1-z}\,\widetilde D^{H}_{a}\left(\frac{x}{z},\mu^2\right)
\\ &- k_b(\alphas)\int_0^{1-\epsilon}\frac{dz}{1-z}\;\widetilde D^{H}_{b}(x,\mu^2) .
\end{split}
\label{eq:K-term}
\end{equation}
Combining the first
term with the $R_{ab}$ term into the real-emission kernel
\begin{equation}
P_{ab}^{(R)}(\alphas,z) = K_{ab}(\alphas)\,\frac{1}{1-z} + R_{ab}(\alphas, z),
\label{eq:real-kernel}
\end{equation}
and the second term with the $B_{ab}$ term, the evolution equation reads
\begin{equation}
\begin{split}
\frac{\partial\widetilde D^{H}_{b}(x,\mu^{2})}{\partial\ln\mu^{2}} = {}&\sum_{a}\int_{x}^{1-\epsilon} dz\, P_{ab}^{(R)}(\alphas,z)\,\widetilde D^{H}_{a}\left(\frac{x}{z}, \mu^{2}\right)
\\ &+\left[b_b(\alphas) - k_b(\alphas)\int_0^{1-\epsilon}\frac{dz}{1-z}\right]\widetilde D^{H}_{b}(x,\mu^{2}) .
\end{split}
\label{eq:pb-before-sumrule}
\end{equation}
The first term describes real emissions, the second one virtual corrections.

The virtual term is eliminated with the momentum sum rule,
Eq.~\eqref{eq:timelike-kernel-sum-rule}, which in the notation of
Eq.~\eqref{eq:branching-convention} reads
\begin{equation}
\sum_a\int_0^1 dz\,z\,P_{ab}(\alphas,z)=0 \qquad \text{(for any parent } b) .
\label{eq:sumrule-compact}
\end{equation}
We insert it into Eq.~\eqref{eq:pb-before-sumrule} by subtracting the momentum sum integral
in the square bracket:
\begin{equation}
\begin{split}
\frac{\partial\widetilde D^{H}_{b}(x,\mu^{2})}{\partial\ln\mu^{2}} = {}&\sum_{a}\int_{x}^{1-\epsilon} dz\, P_{ab}^{(R)}(\alphas,z)\,\widetilde D^{H}_{a}\left(\frac{x}{z}, \mu^{2}\right)
\\ &+\left[b_b(\alphas) - k_b(\alphas)\int_0^{1-\epsilon}\frac{dz}{1-z}
 -\sum_a\int_0^1 dz\,z\,P_{ab}(\alphas,z)\right]\widetilde D^{H}_{b}(x,\mu^{2}) .
\end{split}
\label{eq:pb-sumrule-inserted}
\end{equation}
Using the decomposition~\eqref{eq:splitting_function} for $P_{ab}$ in the last term, the
$B_{ab}$ contribution cancels $b_b$; since $\int_0^1dz\,z/(1-z)_+=-1$, the $K_{ab}$ contribution combines with the second term
in the bracket to $-k_b\int_0^{1-\epsilon}dz\,z/(1-z)$, and the $R_{ab}$ contribution can be
restricted to $z<1-\epsilon$. Using Eq.~\eqref{eq:real-kernel} we obtain
\begin{equation}
\frac{\partial\widetilde D^{H}_{b}(x,\mu^{2})}{\partial\ln\mu^{2}} = \sum_{a}\int_{x}^{1-\epsilon} dz\, P_{ab}^{(R)}(\alphas,z)\,\widetilde D^{H}_{a}\left(\frac{x}{z}, \mu^{2}\right)
 - \left[\sum_{a}\int_{0}^{1-\epsilon}dz\, z\, P^{(R)}_{ab}(\alphas, z)\right]\widetilde D^{H}_{b}(x,\mu^{2}) .
\label{eq:pb-evolution-derived}
\end{equation}
The virtual contributions are thus expressed entirely through integrals of the real-emission
kernels, at any order in \alphas. In the spacelike case the real-emission term sums over
the parents of the evolving parton, while the sum rule sums over its daughters, so that the
indices have to be interchanged when the sum rule is inserted~\cite{Hautmann:2017xtx}. In
the timelike case both terms of Eq.~\eqref{eq:pb-evolution-derived} involve the same kernels
$P_{ab}$ summed over the daughters $a$.
An explicit LO example for quark and gluon is given in Appendix~A of Ref.~\cite{Jung:2026aa}.

\subsection{Timelike Sudakov form factor and parton-branching chain}\label{sec:timelike-sudakov}
For the following we relabel the evolving parton as $a$ and its daughters as $b$, and write the
real-emission kernels as $P^{(R)}_{ba}(\alphas,z)=\frac{\alpha_s(\mu^2)}{2\pi}P^{R,T}_{ba}(z,\mu^2)$
(the superscripts $R$ and $T$ stand for {\it real} and {\it timelike}; at NLO $P^{R,T}_{ba}$ contains
a term of order \alphas). Eq.~\eqref{eq:pb-evolution-derived} then reads
\begin{equation}
 \frac{\partial\widetilde D_a^H(x,\mu^2)}{\partial\ln\mu^2}
 = \frac{\alpha_s(\mu^2)}{2\pi}
 \sum_b\int_x^{1-\epsilon}dz\,P_{ba}^{R,T}(z,\mu^2)\,
 \widetilde D_b^H\!\left(\frac{x}{z},\mu^2\right)
 -\frac{\alpha_s(\mu^2)}{2\pi}\,\mathcal V_a^T(\mu^2)\,
 \widetilde D_a^H(x,\mu^2),
\label{eq:timelike-momentum-weighted-evolution}
\end{equation}
with
\begin{equation}
 \mathcal V_a^T(\mu^2)
 \equiv \sum_b\int_0^{1-\epsilon}dz\,z\,P^{R,T}_{ba}(z,\mu^2),
\label{eq:virtual-rate}
\end{equation}
where $b$ runs over all daughter partons, including the flavour and antiflavour
multiplicities in the singlet channel. The associated timelike Sudakov form factor is
\begin{equation}
 \Delta_a^T(\mu^2,\mu_0^2)
 =\exp\left[-\int_{\mu_0^2}^{\mu^2}\frac{d\mu'^2}{\mu'^2}
 \frac{\alpha_s(\mu'^2)}{2\pi}\,
 \mathcal V_a^T(\mu'^2)\right].
\label{eq:timelike-sudakov}
\end{equation}
The last term in Eq.~\eqref{eq:timelike-momentum-weighted-evolution} can be expressed as a
derivative of $\Delta_a^T$, and integrating Eq.~\eqref{eq:timelike-momentum-weighted-evolution} gives
\begin{eqnarray}
 \widetilde D^H_a(x,\mu^2)&=&\Delta_a^T(\mu^2,\mu_0^2)\,\widetilde D^H_a(x,\mu_0^2) \nonumber \\ 
 & & +\sum_b\int_{\mu_0^2}^{\mu^2}\frac{d\mu'^2}{\mu'^2}\,\Delta_a^T(\mu^2,\mu'^2)\,
 \frac{\as(\mu'^2)}{2\pi}\int_x^{1-\epsilon}dz\,P^{R,T}_{ba}(z,\mu'^2)\,
 \widetilde D^H_b\!\left(\frac{x}{z},\mu'^2\right).
\label{eq:timelike-pb-integral}
\end{eqnarray}
As in the spacelike case~\cite{Hautmann:2017xtx,Hautmann:2017fcj}, the Sudakov form factor
is built from the daughters of the evolving parton, $\sum_b\int zP_{ba}$, as a consequence of
the same momentum sum rule; at LO the spacelike and timelike Sudakov form factors are
identical. In contrast to the spacelike case, where the PDF of $a$ is fed by its parents,
$\sum_b P^{S}_{ab}$, the FF of $a$ is fed by its daughters, $\sum_b P^{T}_{ba}$, i.e.\ by the
same kernel combination as in the Sudakov form factor.

Iterating Eq.~\eqref{eq:timelike-pb-integral} generates a chain of branchings starting at
$\mu_0$, in which a parton $b$ evolves with $\Delta^T_b$ to the next branching, where it is
replaced by a parton $a$ with $x\to zx$. In the timelike case $a$ is the physical
\emph{parent} of $b$: the chain runs from the hadron towards the initiating parton. Since the
scale of the next branching is generated with $\Delta_b^T$, normalised to the daughters of
$b$, while the new parton $a$ is selected among the parents of $b$, every branching of $b$ is
multiplied by~\cite{Jung:2026aa}
\begin{equation}
 w_b(\mu'^2)=\frac{\sum_a\int_0^{1-\epsilon}dz\,zP^{R,T}_{ba}(z,\mu'^2)}
                  {\sum_c\int_0^{1-\epsilon}dz\,zP^{R,T}_{cb}(z,\mu'^2)}.
\label{eq:timelike-weight}
\end{equation}
The two sums in the ratio correspond to different flavour-transition directions.

The factor depends only on the evolving parton $b$. Its numerator describes the kernel combination used to select the physical parent $a$ of $b$, whereas its denominator is the kernel combination entering the Sudakov form factor of $b$, which is normalised to its daughters $c$. These two combinations are generally different in timelike evolution because the off-diagonal splitting kernels are not symmetric, $P^T_{qg}\neq P^T_{gq}$. The weight therefore compensates for the difference between the Sudakov normalisation and the selection of the physical parent. It is identically one in the spacelike case, where both the Sudakov form factor and the selection of the next parton involve the daughters of the evolving parton.

\paragraph{Heavy-flavour thresholds.}
In the timelike variable-flavour-number scheme the heavy-quark fragmentation
functions are generated dynamically: below the threshold $\mu = m_h$
($h = c, b$) they vanish, and at $\mu = m_h$ they are fixed by the
$\overline{\rm MS}$ matching conditions of Ref.~\cite{Cacciari:2005ry}. In contrast to the
spacelike case, where the matching starts at ${\cal O}(\alphas^2)$, the heavy-quark FF is
non-zero at threshold already at ${\cal O}(\alphas)$:
\begin{eqnarray}
  D_h(x,m_h^2) & = & D_{\bar h}(x,m_h^2)
  = \frac{\alpha_s(m_h^2)}{2\pi}\int_x^1\frac{dz}{z}\,K(z)\,
    D_g\!\left(\frac{x}{z},m_h^2\right), \nonumber \\
  K(z)  & = & C_F\,\frac{1+(1-z)^2}{z}\,\bigl[-1-2\ln z\bigr],
  \label{eq:hqmatching}
\end{eqnarray}
while the gluon and light-quark fragmentation functions, as well as
$\alpha_s$, are continuous across the threshold. The kernel describes the
emission of a gluon off the heavy quark, $h\to h\,g$; the term $\propto\ln(\mu^2/m_h^2)$ of
the general matching condition vanishes for thresholds placed at the quark masses.

Since Eq.~(\ref{eq:hqmatching}) is a real contribution without a corresponding virtual term,
it cannot be included through the Sudakov form factor (a step of $\Delta^T_g$ at $m_h$ would
deplete $D_g$). Instead, the chain of a gluon is stopped at exactly $\mu = m_h$ and restarted
from there, which is unbiased since the Sudakov form factor factorises. At $m_h$ the gluon
either continues as a gluon or is converted into a heavy quark or antiquark, selected with
an auxiliary probability $p$ and a compensating event weight, such that $D_g$ remains
continuous and each of $D_h$ and $D_{\bar h}$ receives the full contribution of
Eq.~(\ref{eq:hqmatching}). The heavy quark then evolves from $m_h$ with the $n_f+1$ flavour
splitting functions; its transverse momentum is obtained with the same kinematic
prescription (Sec.~\ref{sec:tmd-kinematics}) as for an ordinary branching at the scale $m_h$.
The details of the sampling are given in Sec.~4.2 of Ref.~\cite{Jung:2026aa}; the results
are independent of $p$ (we use $p=0.2$).

\subsection{Benchmark of the collinear evolution}\label{sec:benchmark}
\begin{figure}[htb]
\centering
\includegraphics[width=0.32\linewidth]{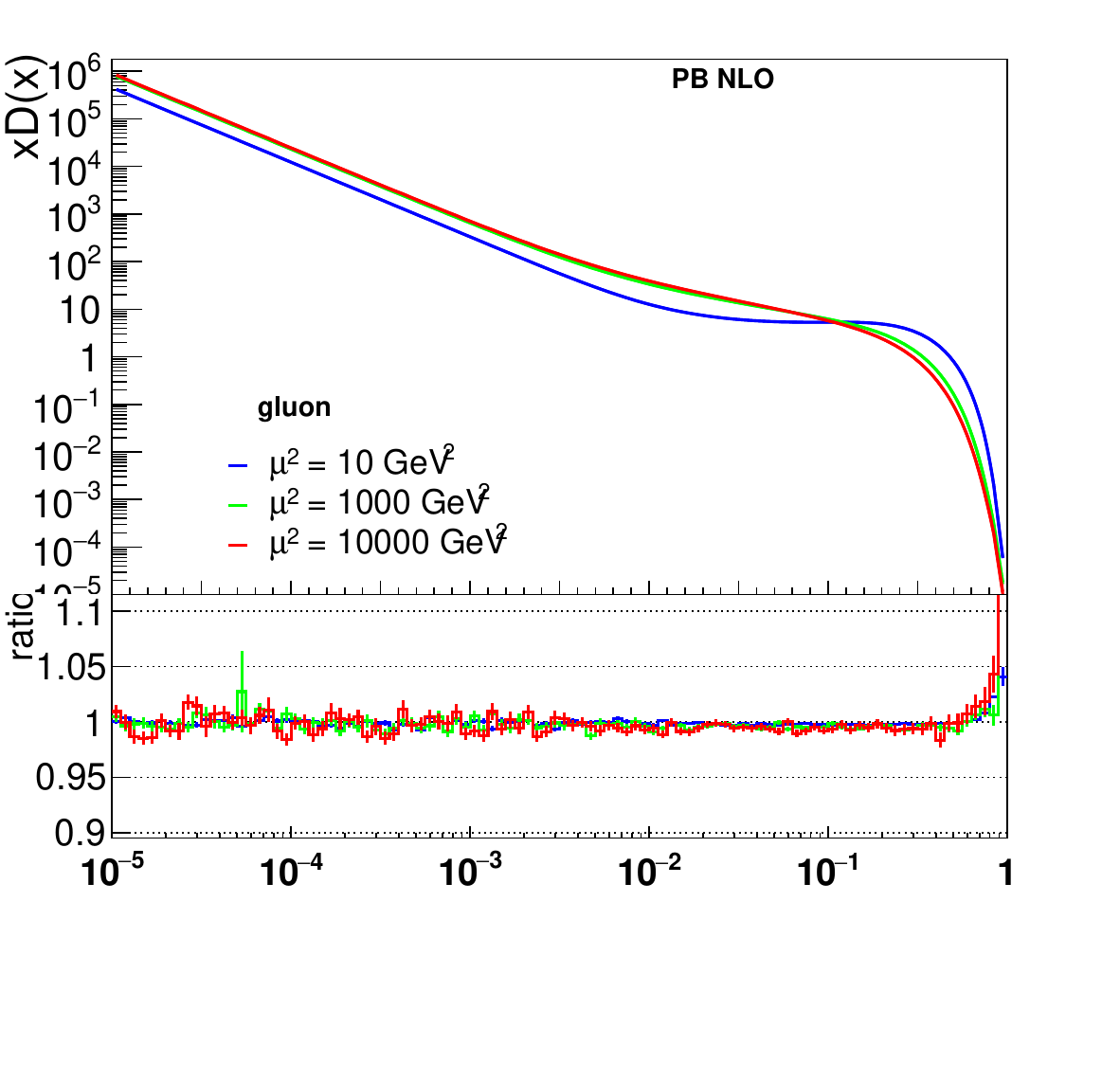}
\includegraphics[width=0.32\linewidth]{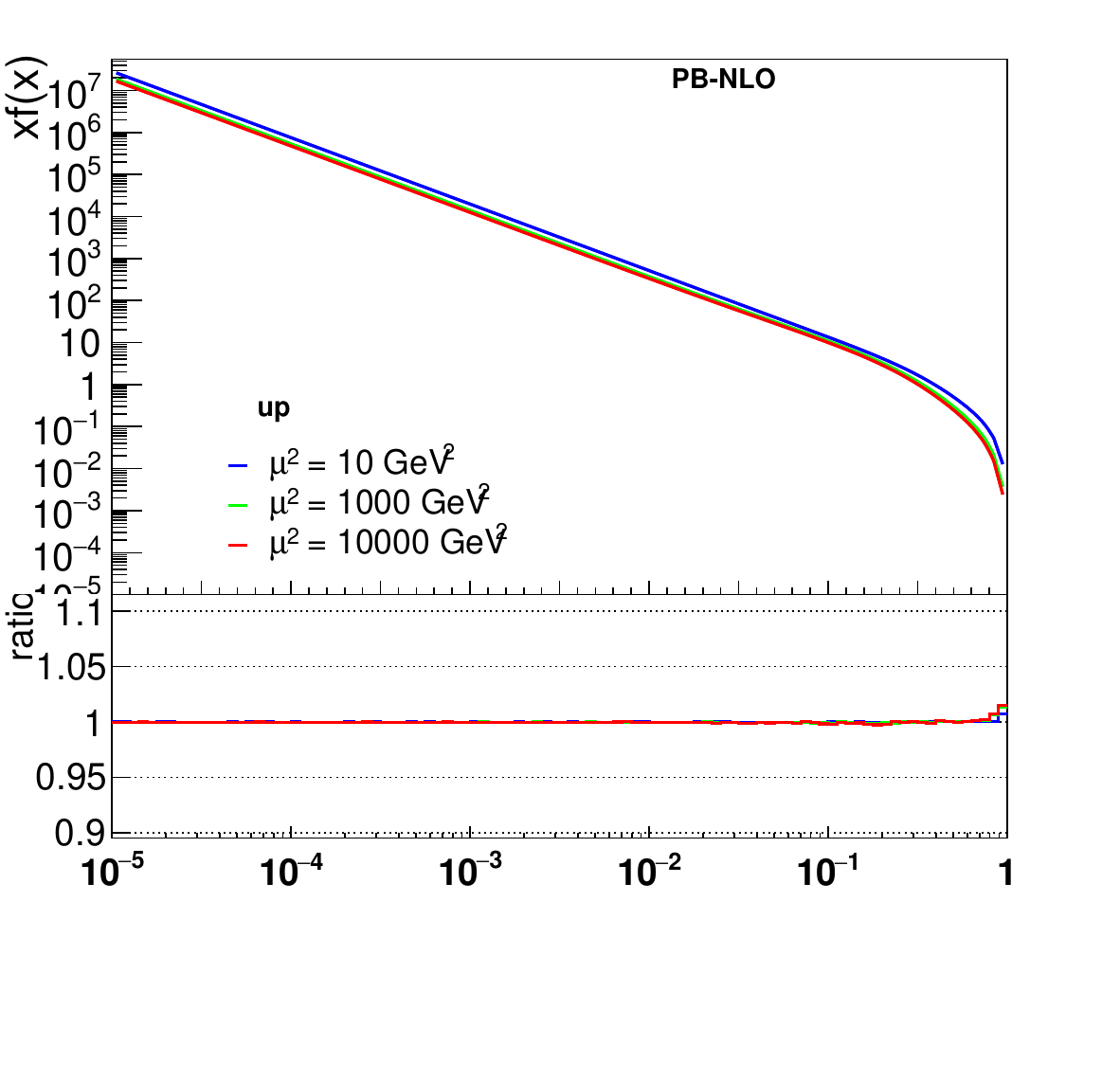}
\includegraphics[width=0.32\linewidth]{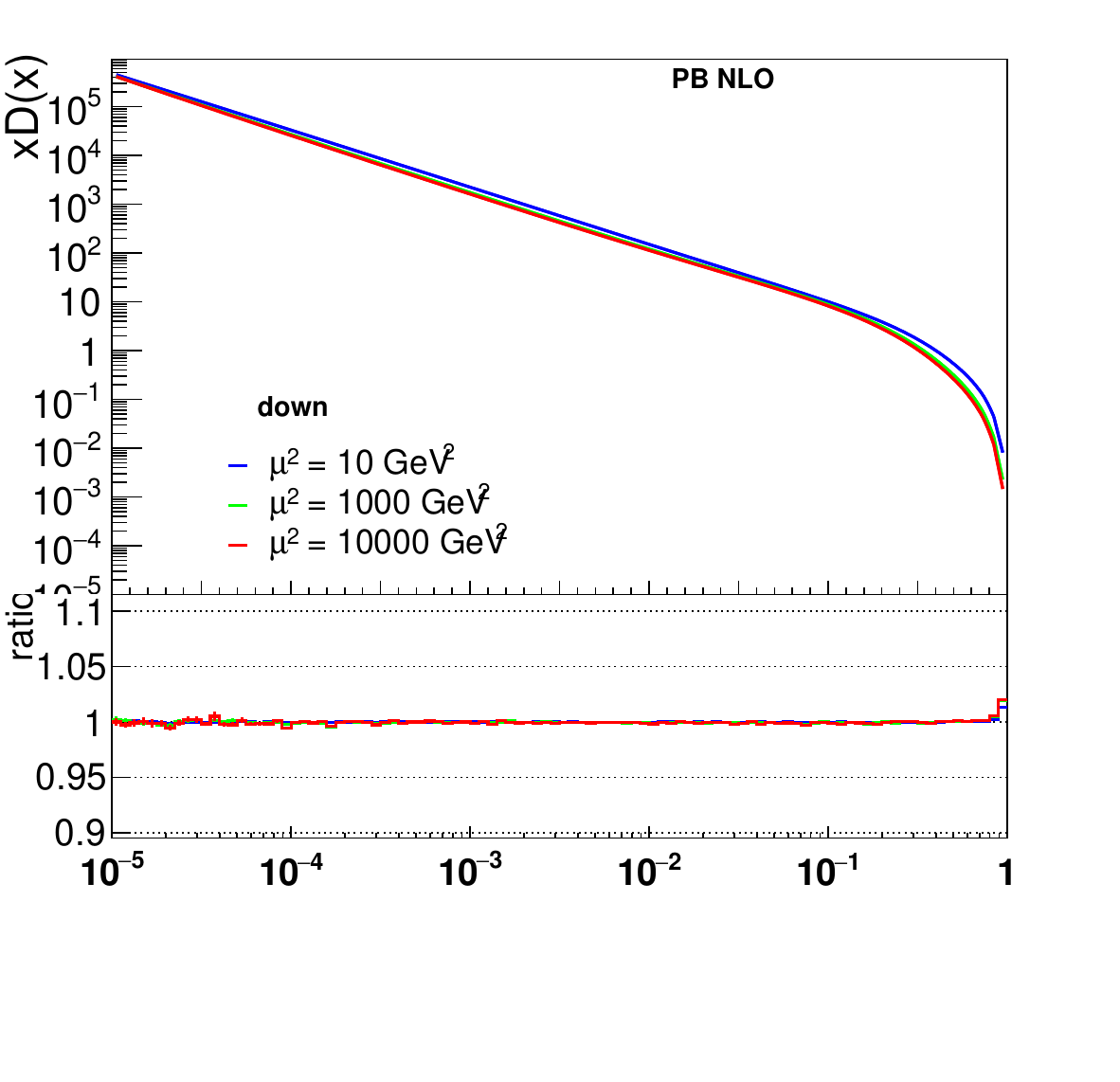}
\vspace*{-0.5cm}
\cprotect\caption {\small Momentum-weighted fragmentation functions $xD(x,\mu^2)$ of the gluon, up and down quark
after timelike NLO evolution with the \PB\ method (histograms) and with \apfel~\cite{Bertone:2017gds,Bertone:2013vaa}
(lines) from the same starting distributions, Eq.~(\ref{eq:akk}), at $\mu^2=10$, $10^3$ and $10^4$~\GeV$^2$.
The lower panels show the ratio \PB/\apfel.}
\label{fig:Validation}
\end{figure}

The collinear \PB\ evolution, including the matching of Eq.~\eqref{eq:hqmatching}, has been
benchmarked against \apfel\ for all flavours in Ref.~\cite{Jung:2026aa}, using the reference
setup of Ref.~\cite{Bertone:2015cwa}. Here we show the comparison for the starting
distributions which are also used as a reference in the fit of Sec.~\ref{sec:fit}.
We use $Q_0=1.37$~\GeV\ ($Q_0^2\simeq1.9~\GeV^2$, as in the fit) and the pion starting
distributions of Ref.~\cite{Albino:2005me},
\begin{eqnarray}
xD_g(x,Q_0^2) & = &   429  x^2 (1 -x)^{5.82} \nonumber \\
xD_u(x,Q_0^2) & = & 0.447  x^{-1.58}  (1 -x)^{1.01}\nonumber \\
xD_d(x,Q_0^2) & = & 0.833 x^{-1.17}  (1 - x)^{1.39}\nonumber \\
xD_s(x,Q_0^2) & = & 0.519  x^{-0.365}  (1 - x)^{1.96} 
\label{eq:akk}
\end{eqnarray}
with all other distributions vanishing at $Q_0$. The strong coupling is set to $\asmz= 0.118$
and evolved at NLO, the splitting functions are taken at NLO, and the heavy-flavour
thresholds are at $m_c=1.47$~\GeV\ and $m_b=4.5$~\GeV\ with the matching of
Eq.~\eqref{eq:hqmatching}. 
The \PB\ predictions of the quark and gluon FFs are compared in Fig.~\ref{fig:Validation} with
those obtained from \apfel\ under the same conditions. This is a technical test of the
evolution down to $x=10^{-5}$; FFs are physically meaningful only at much larger $x$. The
\PB\ and \apfel\ results agree within the Monte Carlo fluctuations.

\begin{figure}[htb]
\centering
\includegraphics[width=0.32\linewidth]{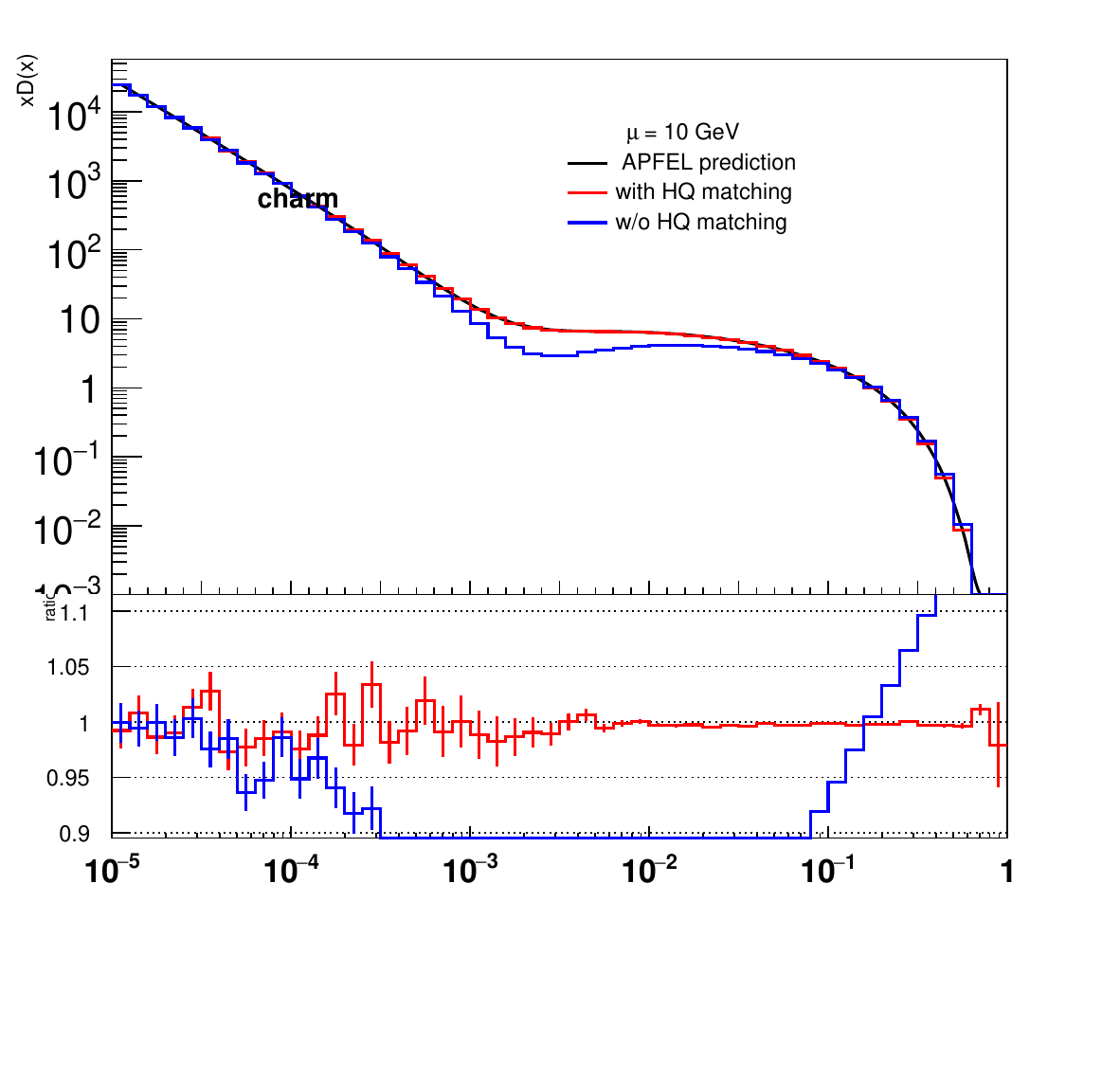}
\includegraphics[width=0.32\linewidth]{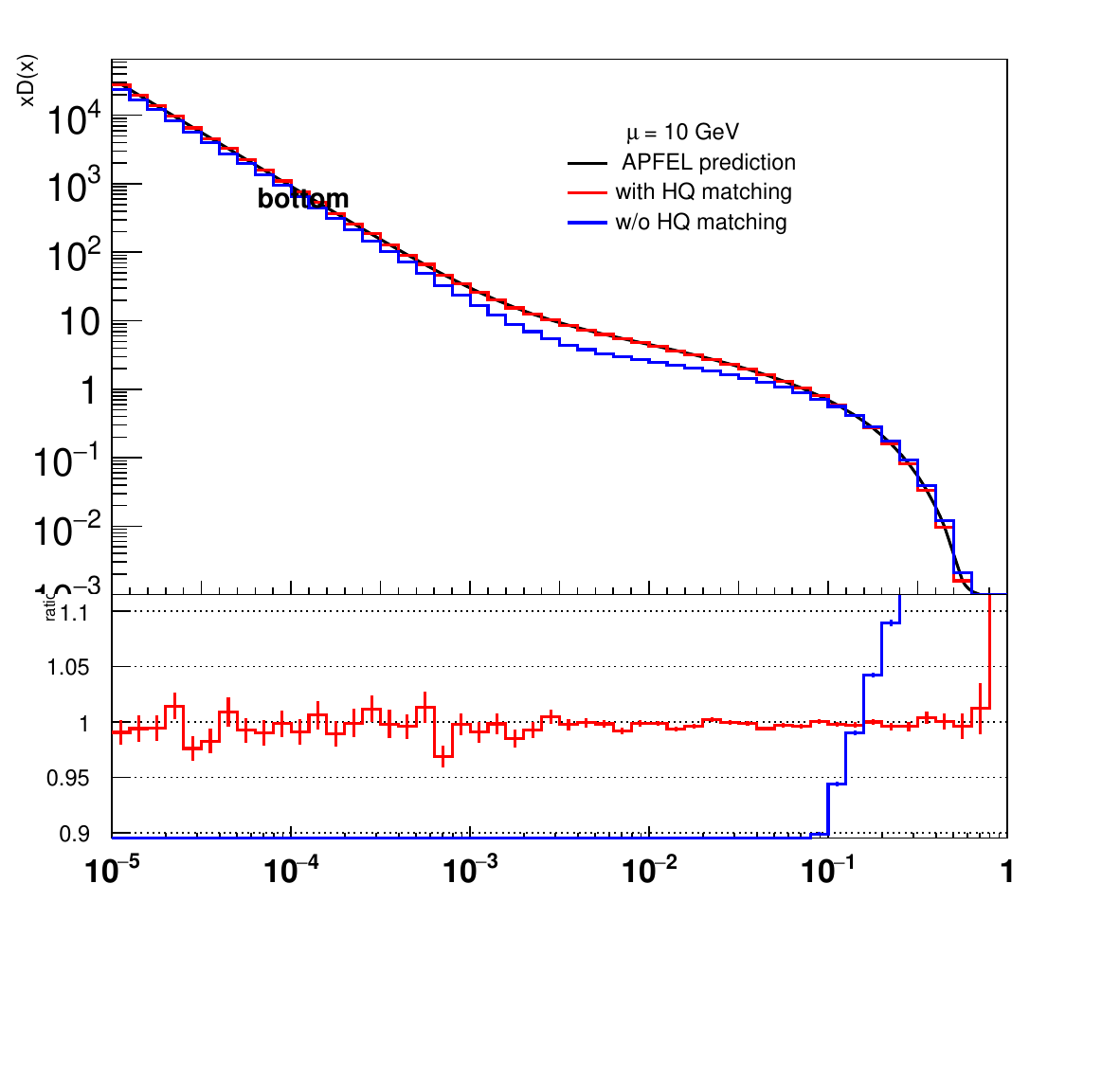}
\vspace*{-0.5cm}
\cprotect\caption {\small Charm (left) and bottom (right) fragmentation functions $xD(x,\mu^2)$ at $\mu=10$~\GeV\
from \PB\ timelike NLO evolution with (red) and without (blue) the heavy-flavour matching of
Eq.~\eqref{eq:hqmatching}, compared with \apfel~\cite{Bertone:2017gds,Bertone:2013vaa} (with matching).
The lower panels show the ratio to \apfel.}
\label{fig:HFmatching}
\end{figure}

The effect of the heavy-flavour matching is shown in Fig.~\ref{fig:HFmatching} for the charm and
bottom FFs at $\mu=10$~\GeV. Without the matching of Eq.~\eqref{eq:hqmatching} the heavy-quark FFs
are significantly lower for  $x<0.1$ while with the matching the \PB\ result agrees with \apfel.

\section{Kinematics and transverse momentum distributions}\label{sec:tmd-kinematics}
For collinear distributions the relation between the evolution variable and the
kinematics of the branching plays no role, as long as \as\ is evaluated at the evolution scale and a fixed cut $1-\epsilon$ is used. As soon as \as\  depends on
the transverse momentum of the emission, and in any case when transverse momentum
distributions are constructed, this relation becomes essential: it fixes the
transverse momentum of every emitted parton. In the spacelike \PB\ distributions angular
ordering is applied~\cite{Hautmann:2017fcj,Hautmann:2017xtx}.
We apply angular ordering also in timelike evolution.

\begin{wrapfigure}{r}{0.4\textwidth}
\begin{center}
\includegraphics[width=5cm]{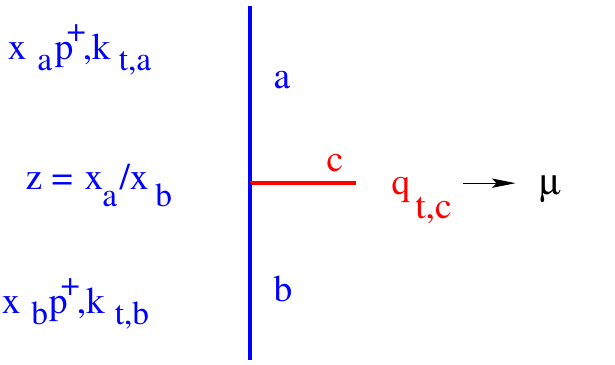}
\caption{Illustration of a general splitting process: $b\to a +c $}
\label{scale-qt-association}
\end{center}
\end{wrapfigure}

\subsection{Angular ordering}
In angular-ordered evolution the evolution scale $\mu'$ is identified with the energy of
the branching parton times the angle that is ordered~\cite{\ccfm}. We denote by \qt\ the
transverse momentum of the emitted partons with respect to the direction of the parent,
and by $z$ the momentum fraction of the daughter that is followed in the evolution. In
the small-angle limit the relation between \qt\ and $\mu'$ follows directly from the
energies of the daughters (Fig.~\ref{scale-qt-association}).

\paragraph{Spacelike branching $b\to a+c$.}
The ordered angle is the angle $\theta_c$ of the emitted parton $c$, with energy
$(1-z)E_b$, relative to the incoming parton $b$. With $\mu'=E_b\theta_c$ one obtains
\begin{equation}
  \qt = (1-z)\,\mu' ,
  \label{eq:qt-spacelike}
\end{equation}
which is the relation used in all \PB\ TMD distributions.

\paragraph{Timelike branching $b\to a+c$.}
In the final state, colour coherence orders the opening angle
$\theta=\theta_a+\theta_c$ of the pair~\cite{Marchesini:1987cf,Marchesini:1983bm}. The daughters carry
energies $zE_b$ and $(1-z)E_b$ and equal and opposite \qt, so
$\theta = \qt/\left(z(1-z)E_b\right)$, and with $\mu'=E_b\theta$
\begin{equation}
  \qt = z(1-z)\,\mu' .
  \label{eq:qt-timelike}
\end{equation}
For soft emissions, $z\to1$, Eqs.~(\ref{eq:qt-spacelike}) and (\ref{eq:qt-timelike})
coincide. They differ for hard branchings: in the timelike case the transverse momentum is
suppressed also for $z\to0$, i.e.\ when the followed parton is the soft one, and it is
bounded by $\qt\le\mu'/4$. 
The branching chain runs from the hadron towards the initiating parton with increasing $\mu'$.
Colour coherence requires that the opening angles decrease along the chain from the initiating
parton towards the hadron, $\theta_{i+1}<\theta_i$. Since $\mu'=E\theta$ and the energy of the
followed parton decreases by a factor $z_i$ at each branching, this corresponds to
$\mu'_{i+1}<z_i\,\mu'_i$, which coincides with ordering in $\mu'$ for soft emissions, $z_i\to1$.

In the calculations of this paper \as\ is evaluated at the evolution scale $\mu'$
(\texttt{Iqordering=2} in \updfevolv), so that the collinear FFs are identical to those of the standard DGLAP solution.

\section{Fit of collinear pion fragmentation functions}\label{sec:fit}
\subsection{Setup}
The pion fragmentation functions are determined following Ref.~\cite{Abdolmaleki:2021yjf} within the
\xfitter~\cite{Alekhin:2014irh} framework, in which we have included the timelike \PB\ evolution
of \updfevolv~\cite{Jung:2026aa}. The conditions are chosen as in the \PB\ parton density
fits~\cite{Martinez:2018jxt,MoralFigueroa:2025cev}: starting scale $Q_0^2=1.9~\GeV^2$,
$\asmz = 0.118$, $m_c = 1.47$~\GeV, $m_b=4.5$~\GeV, NLO evolution, and the zero-mass
variable-flavour-number scheme (ZM-VFNS) with the NLO heavy-flavour matching of
Eq.~\eqref{eq:hqmatching}. Since $Q_0<m_c$, the charm and bottom FFs vanish at the starting
scale and are generated dynamically; no intrinsic heavy-flavour component is assumed.

As in the \PB\ parton density fits~\cite{Martinez:2018jxt}, the evolution is performed once with
the Monte Carlo method to obtain an evolution kernel ${\cal K}_{ba}$, which is then folded with
the starting distribution in each step of the fit,
\begin{equation}
 \widetilde D^H_a(x,\mu^2) = \sum_b\int_x^1\frac{dx'}{x'}\,
 {\cal K}_{ba}\!\left(\frac{x}{x'},\mu_0^2,\mu^2\right)\widetilde D^H_b(x',\mu_0^2),
\label{eq:kernel-fold}
\end{equation}
where ${\cal K}_{ba}(z,\mu_0^2,\mu^2)$, with $z=x/x'$, is the momentum-weighted kernel, i.e.\ $z$ times
the number-density kernel, so that the minimisation is not affected by Monte Carlo fluctuations.
A total of $10^{10}$ events were simulated.

The single-inclusive cross sections, in the form published by each experiment (normalised to
$\sigma_{\rm tot}$ or absolute, differential in $z$ or in the hadron momentum $p_h$, see
Tab.~\ref{experiments}), are calculated at NLO, with $z=2E_h/\sqrts$ identified with the momentum
fraction $x$ of the FF.
The measurements of TPC~\cite{TPCTwoGamma:1988yjh},
TASSO~\cite{TASSO:1980dyh,TASSO:1982bkc,TASSO:1988jma}, SLD~\cite{SLD:2003ogn},
OPAL~\cite{OPAL:1994zan}, ALEPH~\cite{ALEPH:1994cbg}, DELPHI~\cite{DELPHI:1998cgx},
BaBar~\cite{BaBar:2013yrg} and Belle~\cite{Belle:2020pvy} cover $\sqrts$ from 10.5 to
91.2~\GeV; the centre-of-mass energies and the $z$ ranges used are listed in
Tab.~\ref{experiments} of the appendix.

The FFs of light flavours and gluons at $Q_0$ are parametrised as
\begin{equation}
D_i^{\pi^\pm} (x, Q_0^2) = N_i\,\frac{x^{\alpha_i} (1 - x)^{\beta_i}\left[ 1 + \gamma_i(1- x)^{\delta_i}\right]}
{B(2 + \alpha_i, \beta_i + 1) + \gamma_i B(2 + \alpha_i, \beta_i + \delta_i + 1)},
\label{eq:ff-param}
\end{equation}
where $\alpha_i, \beta_i, \delta_i$, $\gamma_i$ and $N_i$ are the fit parameters for flavor combinations $i=u^+, d^+, s^+$ and $g$.
The function $B(a,b)$ is the Euler-beta function. 
We assume isospin symmetry for the favored 
($u,\bar{d}$) and unfavored ($\bar{u},d$) components~\cite{Hirai:2007cx,Bertone:2017tyb,Moffat:2021dji} for the $\pi^+$ FFs:
\begin{eqnarray}\label{eq:assumm}
D^{\pi^+}_{u}
&=&
D^{\pi^+}_{\bar{d}}
\nonumber\\
D^{\pi^+}_{\bar{u}}
&=&
D^{\pi^+}_{d}\ .
\end{eqnarray}
We can also use charge conjugation to relate the
above  $\pi^+$ FFs  to the  $\pi^-$ FFs:
\begin{eqnarray}\label{eq:assumm_charge}
D^{\pi^+}_{i}=
D^{\pi^-}_{i},~~~
i=u^+, d^+, s^+,g\ .
\end{eqnarray}
Additionally, for the $s^+$ and $g$ flavors
we impose the condition $\gamma_i{=}\delta_i{=}0$.

Heavy quark distributions are generated dynamically, no intrinsic heavy flavor contribution is assumed.
In total 11 parameters are free; their fitted values are given in
    Tab.~\ref{parFit}.

The fit uses the separation of statistical and correlated systematic uncertainties as
implemented in \xfitter; the uncertainties of the FFs are obtained with the Hessian
(Pumplin) method~\cite{Pumplin:2001ct} with $\Delta\chi^2=1 $.

\subsection{Results}
The fit gives $\chi^2/{\rm ndf}=249/205=1.21$. The partial $\chi^2$ values are listed in
Tab.~\ref{chi2Fit}; they agree with those of the same fit performed with \apfel\ evolution,
which gives the same total $\chi^2$, as expected from the agreement of the evolution
(Sec.~\ref{sec:benchmark}). The $p$-value of 0.02 is dominated by DELPHI (42 for 21 points),
SLD (54/34), OPAL (34/24) and TASSO at 44~\GeV\ (16/6).
\begin{figure}[htb]
\centering
\includegraphics[width=0.32\linewidth]{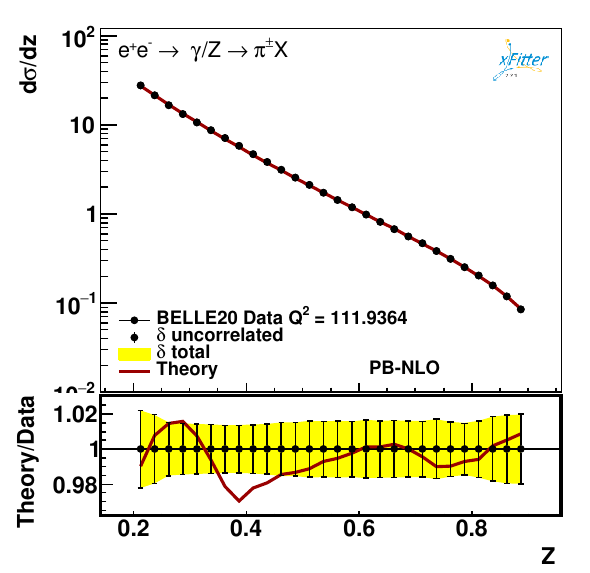}
\includegraphics[width=0.32\linewidth]{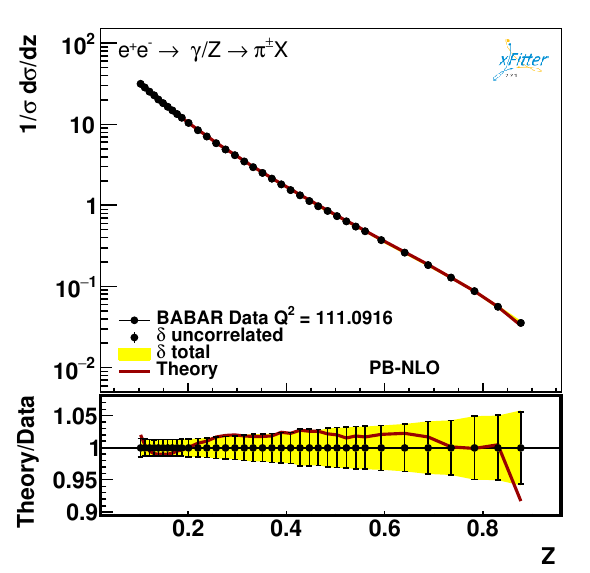}
\includegraphics[width=0.32\linewidth]{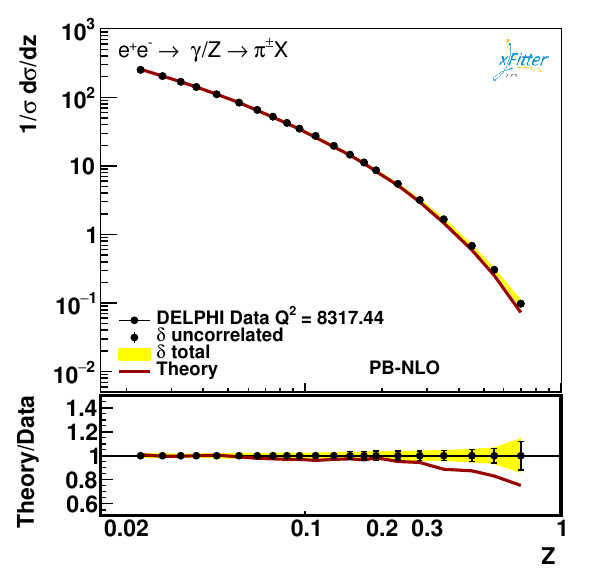}
\cprotect\caption {\small Single-inclusive charged-pion cross sections measured by Belle~\cite{Belle:2020pvy},
BaBar~\cite{BaBar:2013yrg} 
 and DELPHI~\cite{DELPHI:1998cgx} compared with the fit using \PB\ evolution (PB-NLO). The lower panels show the ratio of theory to data.}
\label{fig:FitDataComparion}
\end{figure}

\begin{figure}[htb]
\centering
\includegraphics[width=0.24\linewidth]{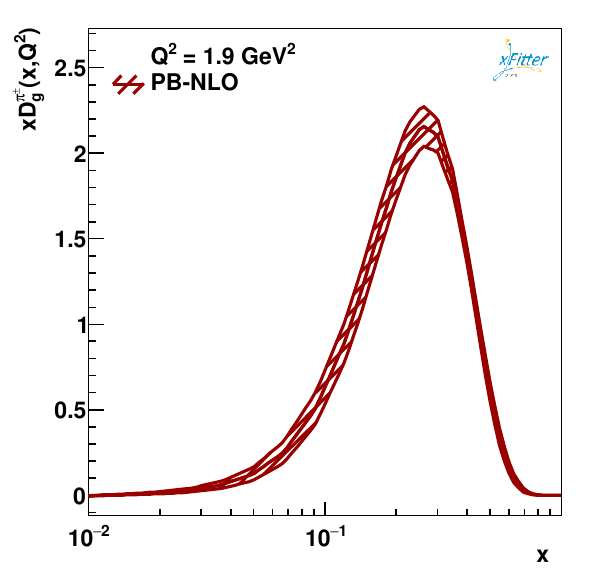}
\includegraphics[width=0.24\linewidth]{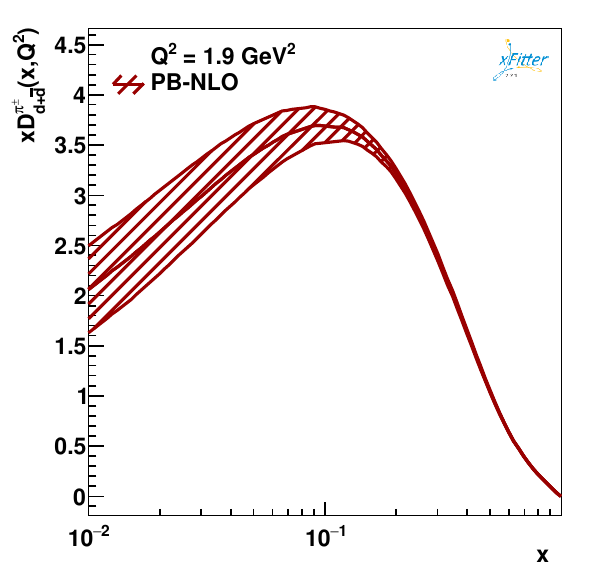}
\includegraphics[width=0.24\linewidth]{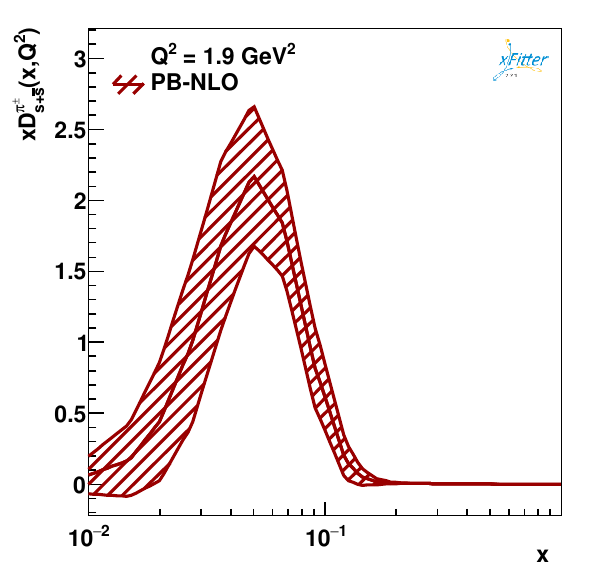}
\includegraphics[width=0.24\linewidth]{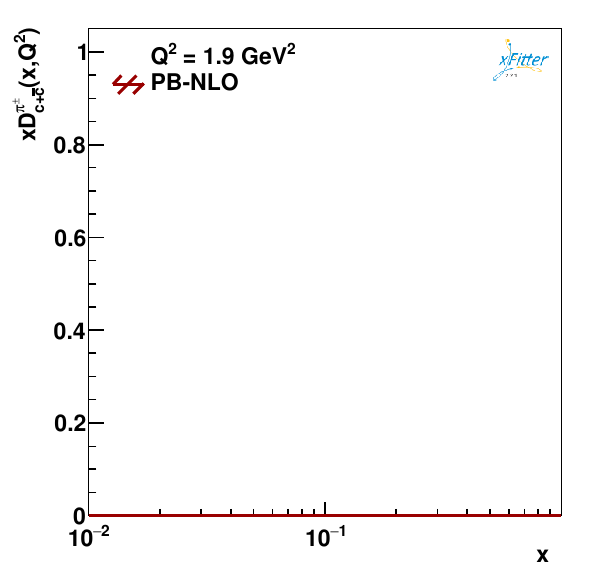}
\cprotect\caption{Charged-pion fragmentation functions $xD^{\pi^\pm}_i(x,Q_0^2)$ of the gluon and of
$d+\bar d$, $s+\bar s$ and $c+\bar c$ at $Q_0^2 = 1.9\, \GeV^2$ from the fit with \PB\ evolution. 
The bands show the uncertainties from the
statistical and systematic uncertainties of the measurements. The charm FF vanishes at the
starting scale.}
\label{fig:fitQ0}
\end{figure}

\begin{figure}[htb]
\centering
\includegraphics[width=0.24\linewidth]{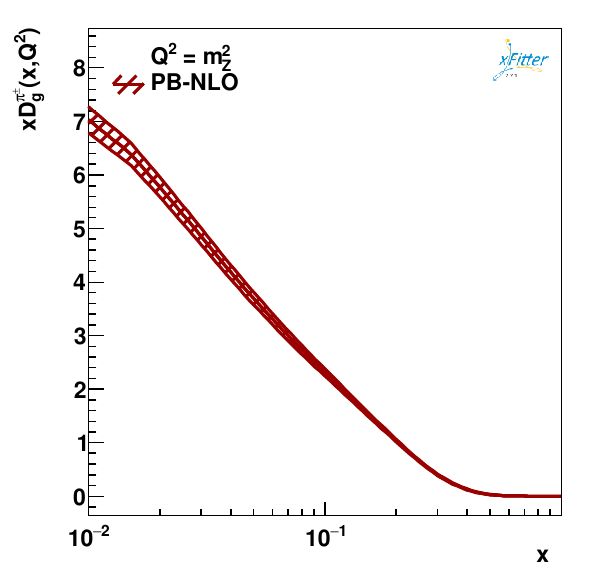}
\includegraphics[width=0.24\linewidth]{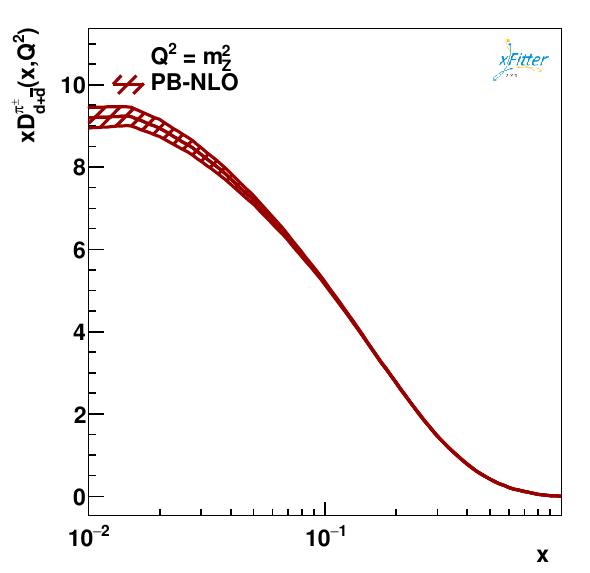}
\includegraphics[width=0.24\linewidth]{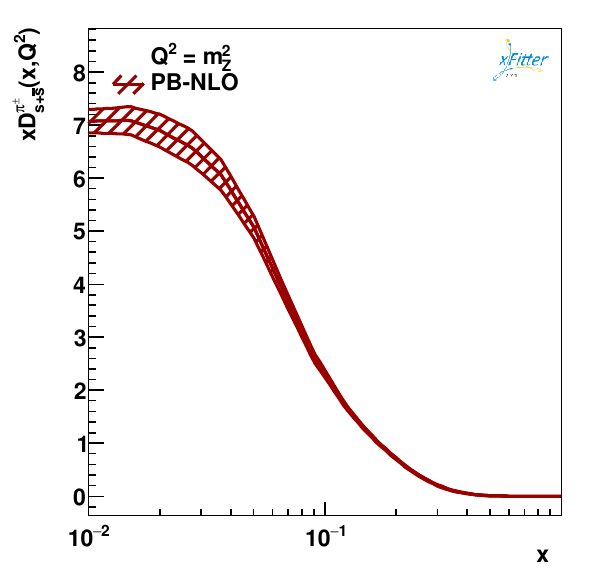}
\includegraphics[width=0.24\linewidth]{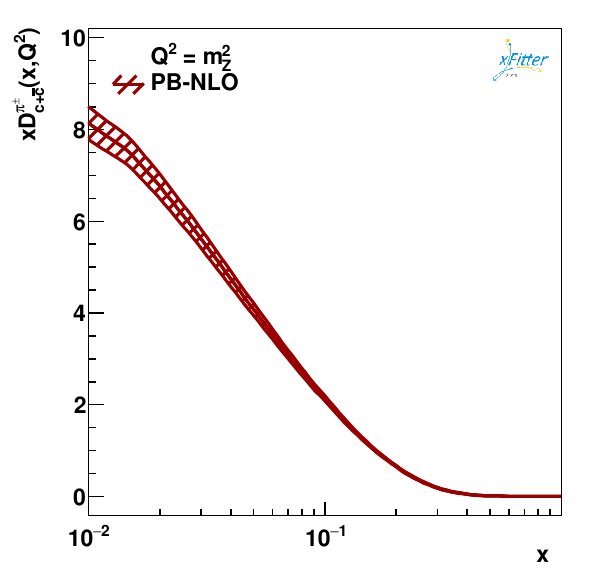}
\cprotect\caption{As Fig.~\ref{fig:fitQ0}, for the gluon, $d+\bar d$, $s+\bar s$ and $c+\bar c$ at
$Q^2=m_{\PZ}^2$.}
\label{fig:fitmz}
\end{figure}

Fig.~\ref{fig:FitDataComparion} compares the predictions with the Belle, BaBar and DELPHI
measurements; the comparison with the other data sets is of similar quality. The fitted FFs
at the starting scale $Q_0^2 = 1.9\, \GeV^2$ are shown in Fig.~\ref{fig:fitQ0}, and those at
$Q^2=m_{\PZ}^2$, including $c+\bar c$, in Fig.~\ref{fig:fitmz}. The $s+\bar s$ and gluon FFs have
larger uncertainties, since the strange quark contributes only through unfavoured
fragmentation, and the gluon enters only through the scaling violations and the NLO
coefficient functions.

\section{TMD fragmentation functions}\label{sec:tmdff}
\begin{figure}[htb]
\centering
\includegraphics[width=0.4\linewidth]{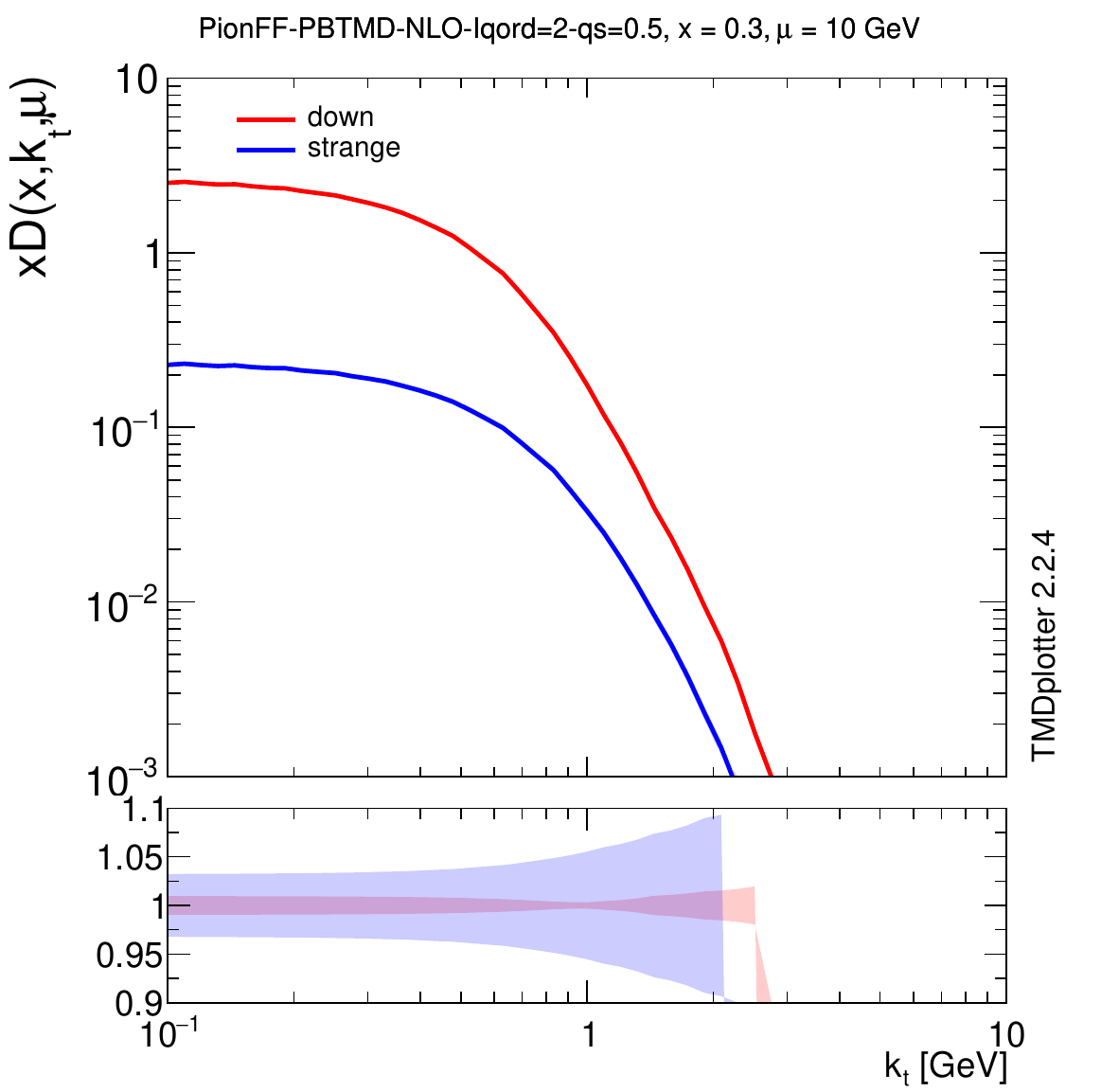}
\includegraphics[width=0.4\linewidth]{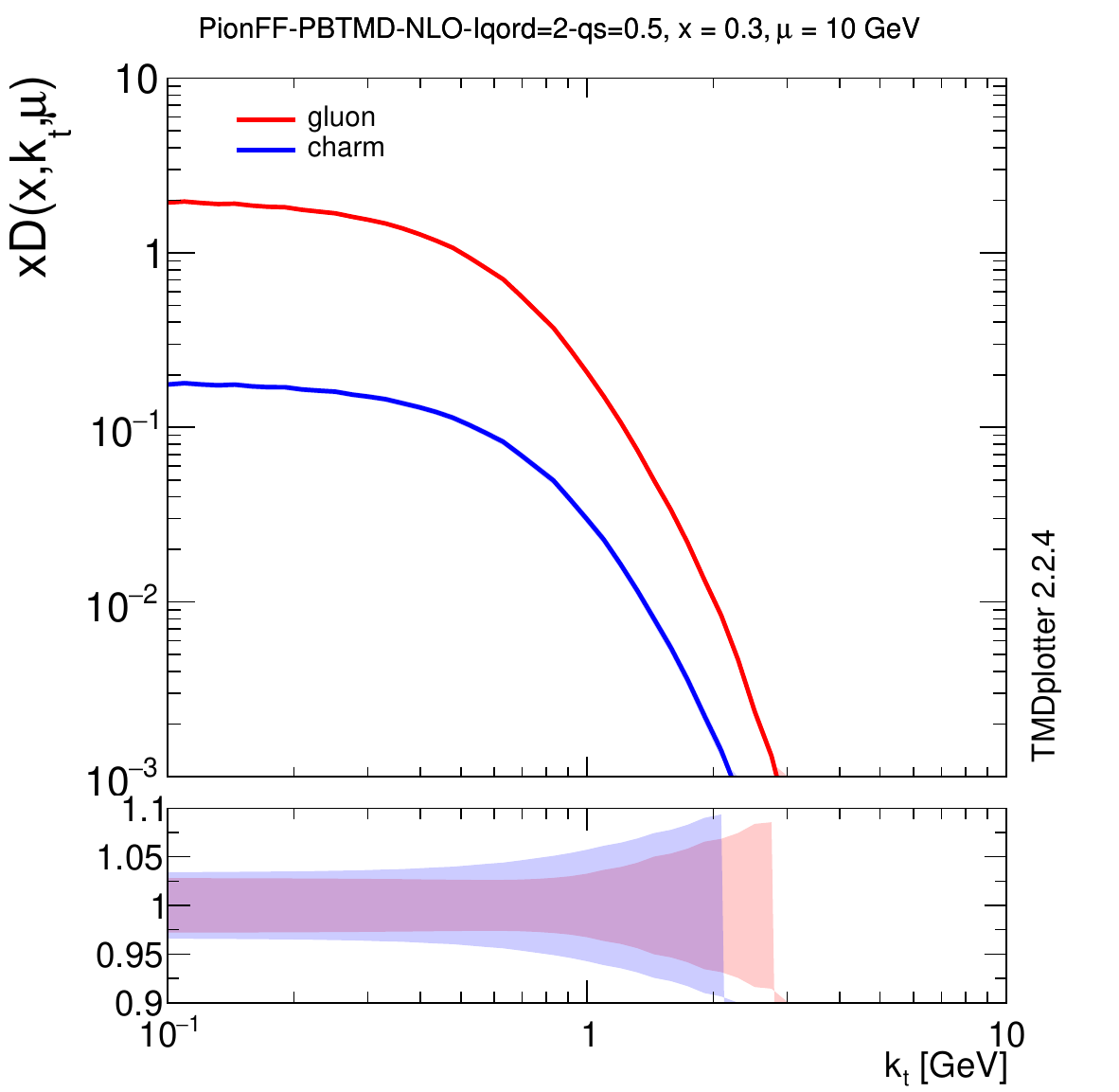}
\cprotect\caption{\PB\ TMD pion fragmentation functions  $xD(x,\kt,\mu)$ at $x=0.3$ and $\mu = 10 $~\GeV, typical for Belle and BaBar, for down and strange quarks (left) and gluon and charm quarks (right). The uncertainty band is obtained from experimental statistical and systematic uncertainties.
An intrinsic \kt\ distribution with width $q_s=0.5$~\GeV\ is included.}
\label{fig:tmdff-10}
\end{figure}

Since every branching is simulated, the PB method provides the transverse-momentum distribution directly, once the relation between the evolution scale and the transverse momentum is fixed. We use angular ordering with the timelike relation $\qt=z(1-z)\mu'$ of Eq.~\eqref{eq:qt-timelike}.

The transverse momentum \kt\ of the \PB\ TMD FF $D_a^H(x,\kt,\mu)$ is the transverse momentum of the initiating parton \(a\) relative to the hadron direction. It is obtained as the vector sum of the transverse momenta \qt\ generated at all branchings in the chain, supplemented by the intrinsic transverse momentum at the starting scale. We use a Gaussian intrinsic-\kt\ distribution with width $q_s=0.5$~\GeV. 
The TMD FFs are normalised such that their integration over transverse momentum reproduces the collinear FFs of Sec.~\ref{sec:fit}:
\begin{equation}
D_a^H(x,\mu^2)
=
\int_0^\infty d\kt^2\,
D_a^H(x,\kt,\mu).
\end{equation}

Here $D_a^H(x,\kt,\mu)$ denotes the TMD fragmentation density per unit $d\kt^2$.
 
\begin{figure}[htb]
\centering
\includegraphics[width=0.4\linewidth]{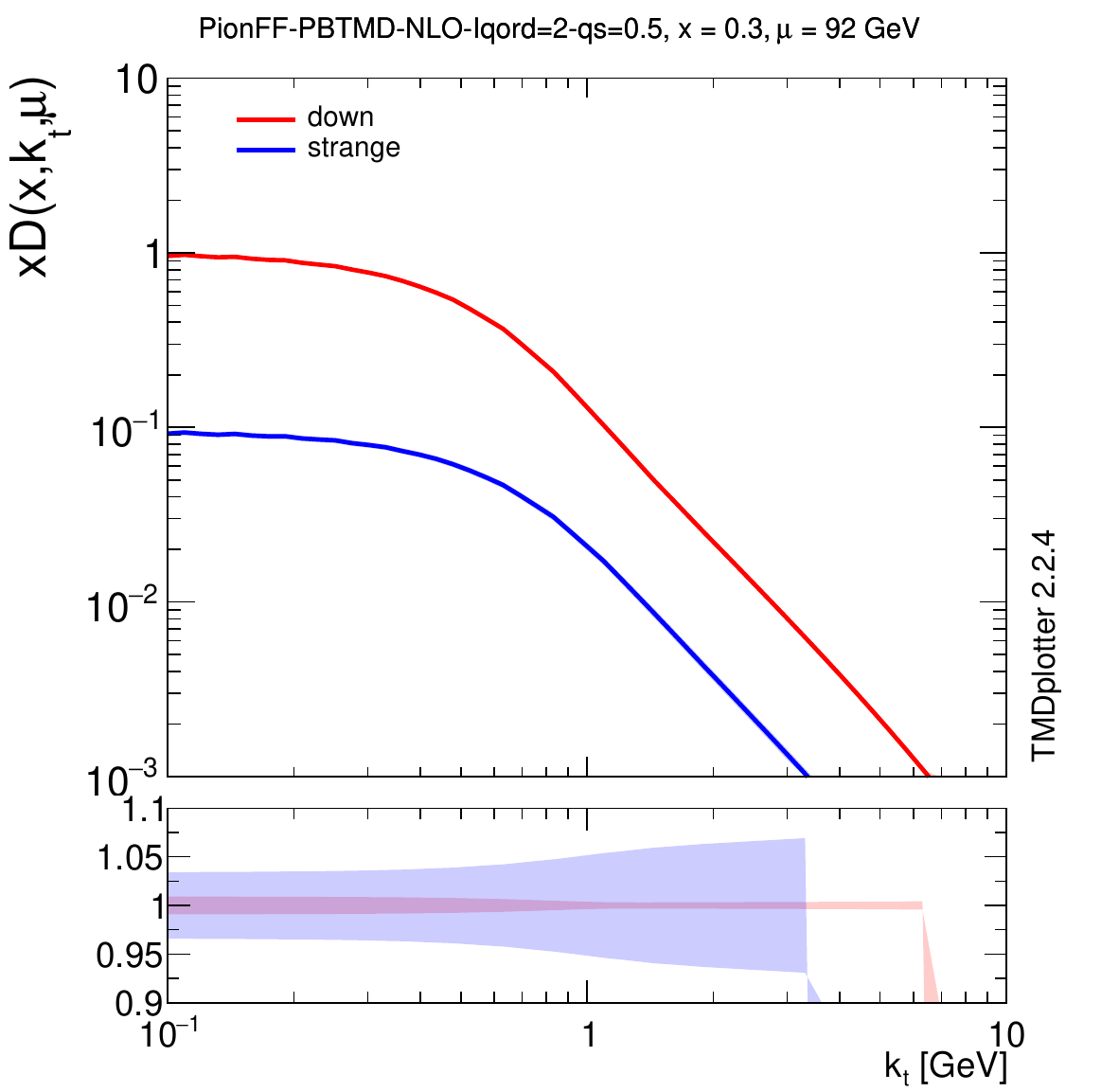}
\includegraphics[width=0.4\linewidth]{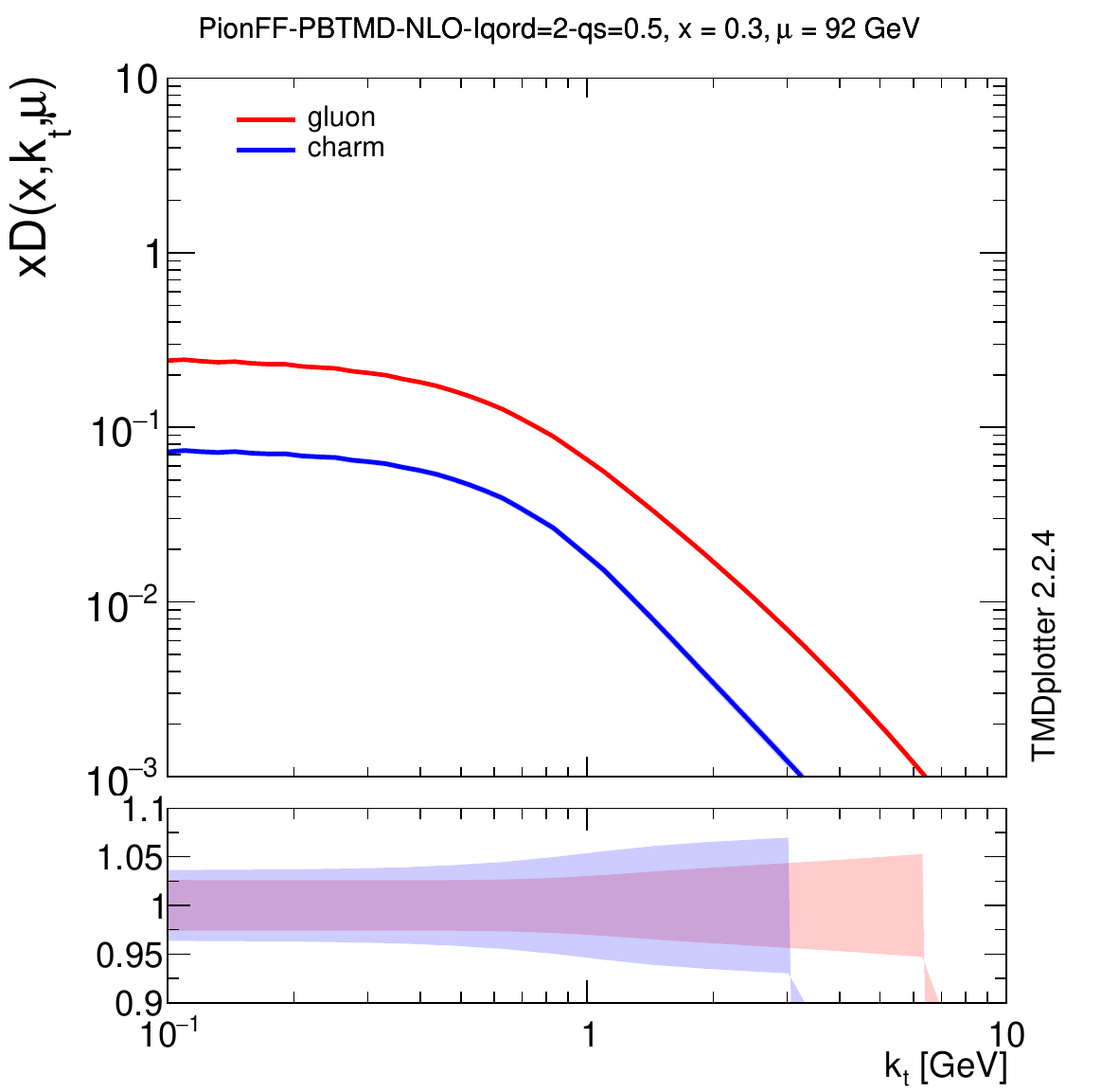}
\cprotect\caption{As Fig.~\ref{fig:tmdff-10}, at $\mu = 92 $~\GeV, typical for the LEP and SLD measurements. The uncertainty band is obtained from experimental statistical and systematic uncertainties.
An intrinsic \kt\ distribution with width $q_s=0.5$~\GeV\ is included.}
\label{fig:tmdff-92}
\end{figure}

The TMD FFs of the down and strange quarks, the gluon and the charm quark at $x=0.3$ are shown
in Fig.~\ref{fig:tmdff-10} for $\mu = 10 $~\GeV, typical for Belle and BaBar, and in
Fig.~\ref{fig:tmdff-92} for $\mu = 92$~\GeV, typical for the LEP and SLD measurements. The
uncertainty bands are obtained from the experimental uncertainties of the fit; they are small
for the $d$ quark and larger for the other flavours, which are only weakly constrained by the
pion data.

\begin{figure}[htb]
\centering
\includegraphics[width=0.4\linewidth]{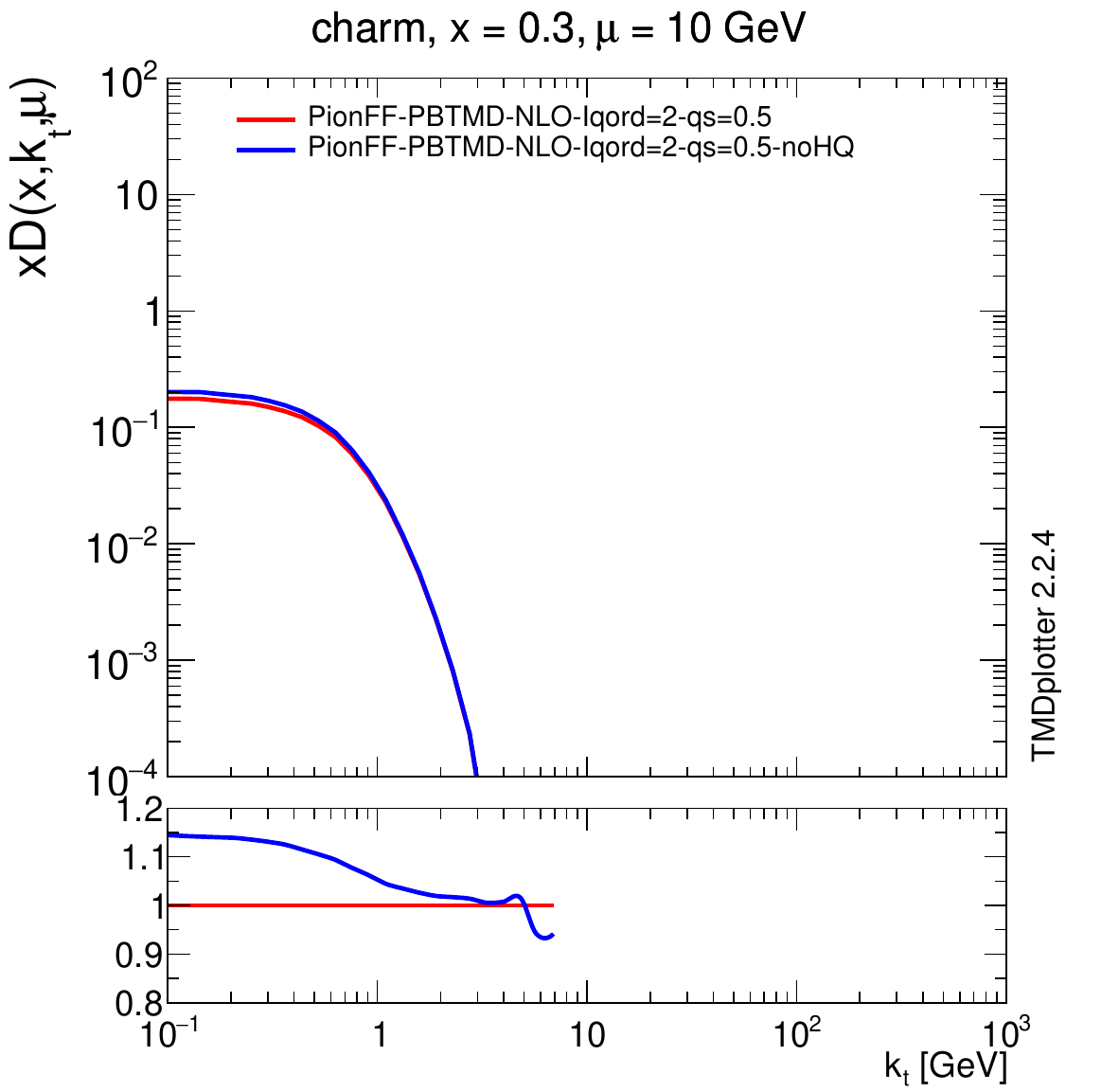}
\includegraphics[width=0.4\linewidth]{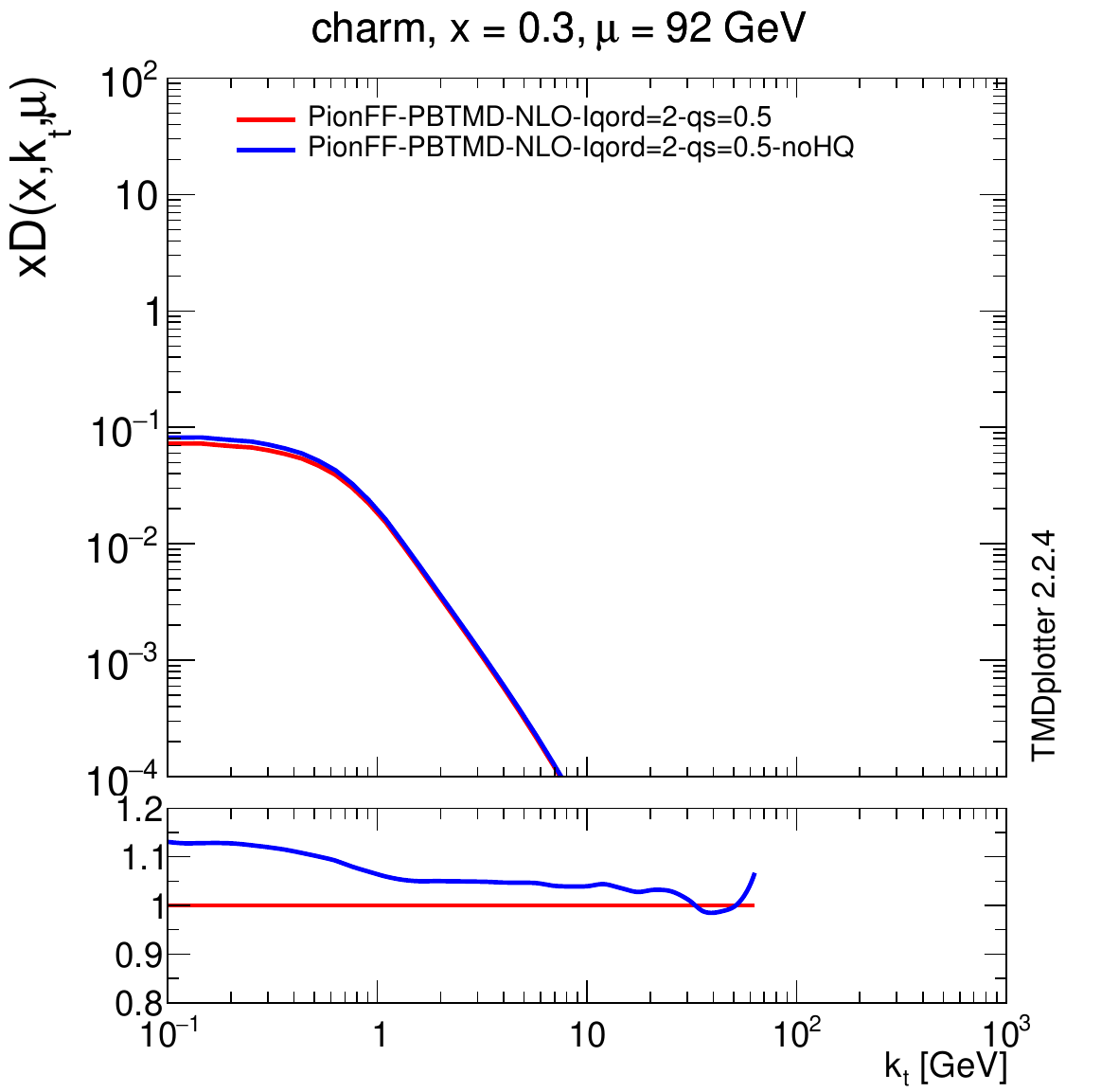}
\cprotect\caption{\PB\ TMD charm-quark fragmentation function into charged pions, $xD_c^{\pi^\pm}(x,\kt,\mu)$, at
$x=0.3$ for $\mu=10$~\GeV\ (left) and $\mu=92$~\GeV\ (right), obtained with (red) and without
(blue, noHQ) the heavy-flavour matching of Eq.~\eqref{eq:hqmatching} at $\mu=m_c$. }
\label{fig:charm}
\end{figure}
Figure~\ref{fig:charm} shows the charm TMD fragmentation function at $x = 0.3$ for $\mu = 10$~\GeV\
and $\mu = 92$~\GeV, obtained from fits with and without the heavy-quark matching term of
Eq.~\eqref{eq:hqmatching}. This term is required for a consistent treatment of heavy flavours at
NLO. It enters at the threshold $\mu=m_c$, where a gluon is converted into a charm quark or antiquark
(Sec.~\ref{sec:timelike-sudakov}).
Although the \kt-integrated charm distribution also changes, the fit
quality is the same with and without the matching term, because charm contributes only a small
fraction to the fitted cross sections. Omitting the matching term would therefore go unnoticed in
the fit, yet leads to an incorrect charm TMD at small \kt. This shows that TMD distributions can be
sensitive to theoretical ingredients that collinear fits do not constrain.

At small \kt\ the distributions are flat and determined mainly by the intrinsic transverse
momentum. Towards large \kt\ they fall steeply. This behaviour is related to the kinematics of
angular-ordered timelike branchings, Eq.~\eqref{eq:qt-timelike}: the transverse momentum generated
at an individual branching is bounded by $\qt=z(1-z)\mu'\leq\mu'/4\leq\mu/4$, whereas the final
\kt\ is obtained from the vector sum of the contributions along the branching chain. Compared with
the spacelike case, where $\qt=(1-z)\mu'$ can reach values up to $\mu'$, the transverse momentum
generated at an individual timelike branching is more restricted, and the perturbative tail of the
TMD FFs in Figs.~\ref{fig:tmdff-10} and~\ref{fig:tmdff-92} is therefore expected to be softer than
that of the \PB\ TMD parton densities at the same scale.

Since the main purpose of this determination is to provide benchmark distributions for parton
showers, we do not determine the model uncertainties of the TMD FFs (variations of $Q_0$, $q_s$,
$\epsilon$ and of the parametrisation) here.

\section{Summary and outlook}\label{sec:summary}

We have derived the timelike DGLAP evolution in the parton branching method. With the
momentum sum rule, which has the same form for timelike and spacelike kernels, the virtual
contributions are expressed through the real-emission kernels at any order; in the timelike
case no interchange of indices is needed. The Sudakov form factor is built from the daughters
of the evolving parton, as in the spacelike case, while the branching chain runs from the
hadron towards the initiating parton and requires the weight of Eq.~\eqref{eq:timelike-weight}.
The NLO heavy-flavour matching, which has no virtual counterpart, is included as a separate
step at the thresholds. For angular-ordered timelike branchings the transverse momentum is
$\qt=z(1-z)\mu'$, which differs from the spacelike relation for hard branchings and limits the
transverse momentum per branching to $\mu'/4$.

The collinear \PB\ evolution agrees with \apfel\ at NLO for all flavours, and the heavy-flavour
matching has a large effect on the charm and bottom FFs. A fit of collinear pion FFs to
$e^+e^-$ data with \xfitter\ using the \PB\ evolution gives $\chi^2/{\rm ndf}=1.21$, identical
to the fit with \apfel\ evolution. 
The TMD FFs are constructed with angular-ordered timelike branchings and are consistent with the fitted collinear FFs upon integration over transverse momentum. Their perturbative transverse-momentum distributions reflect the characteristic kinematics of timelike branchings, $\qt=z(1-z)\mu'$, resulting in a softer transverse-momentum spectrum than in the spacelike case.

The \PB\ TMD FFs provide the benchmark for a final-state parton shower consistent with
collinear FFs, \ffFsr, in analogy to \pdfisr~\cite{Jung:2025mtd} for the initial state.
Further steps are the extension to kaons and protons and the inclusion of semi-inclusive DIS
data, which are sensitive to the flavour separation and to the transverse momentum dependence.

\section*{Acknowledgements}
We acknowledge several very fruitful discussions on timelike evolution with V. Bertone. 
HJ thanks DESY for the opportunity to use the computing facilities needed for this work.
In the preparation of this manuscript, the generative AI tools were used for reviewing, language editing and consistency checks, 
including Claude (Anthropic, model Claude Opus 5.5), ChatGPT (OpenAI), and Qwen.
All results were checked by the authors, who take full responsibility for
the content of this publication.
\clearpage
\appendix

\section{Measurements and fit results}
An overview of the measurements used in the fits together with $\sqrts$ and the kinematic cuts applied in the fits is given in Tab.~\ref{experiments}.
\begin{table*}[htp]
	\caption{
	Measurements of single-inclusive charged-pion production in $e^+e^-$
 annihilation included in the fit, with total centre-of-mass energy $\sqrt{s}$, the fitted $z$ range and the number of data points.
		The measured observable is also listed where $\beta=p_h/E_h$ and $z=2E_h/\sqrt{s}$.
 }
 \begin{center}{
\begin{tabular}{lllccc}
\hline 
\hline 
Observable  & Experiment  & $\sqrt{s}$ [GeV] & $z_{min}, z_{max}$  & $N_{pts}$  &Ref.   \\
\hline 
{\vrule height 10pt depth 0pt width 0pt}   %
$\frac{1}{\sigma_{tot}}\frac{d\sigma^{h}}{dp_{h}}$  & ${\rm BaBar}$  & 10.54 & [0.1031, 0.87801  & 37  & \cite{BaBar:2013yrg} \\
$\frac{d\sigma^{h}}{dz}$  & ${\rm BELLE2020}$  & 10.58 &[0.2125, 0.8875] & 28  & \cite{Belle:2020pvy}  \\ 
$\frac{s}{\beta}\frac{d\sigma^{h}}{dz}$  & ${\rm TASSO12}$  & 12.00 & [0.08, 0.22]  & 4  &\cite{TASSO:1980dyh} \\
$\frac{s}{\beta}\frac{d\sigma^{h}}{dz}$  & ${\rm TASSO14}$  & 14.00 & [0.08, 0.54]  & 9  & \cite{TASSO:1982bkc} \\
$\frac{s}{\beta}\frac{d\sigma^{h}}{dz}$  & ${\rm TASSO22}$  & 22.00 & [0.083, 0.66]  & 8  &\cite{TASSO:1982bkc} \\
$\frac{1}{\beta\sigma_{tot}}\frac{d\sigma^{h}}{dz}$  & ${\rm TPC}$  & 29.00 & [0.095, 0.8]  & 13  &\cite{TPCTwoGamma:1988yjh} \\
$\frac{1}{\sigma_{tot}}\frac{d\sigma^{h}}{dz}$  & ${\rm TASSO34}$  & 34.00 & [0.08, 0.73]  & 9  & \cite{TASSO:1988jma} \\
$\frac{1}{\sigma_{tot}}\frac{d\sigma^{h}}{dz}$  & ${\rm TASSO44}$  & 44.00 & [0.081, 0.68]  & 6  & \cite{TASSO:1988jma}\\
$\frac{1}{\sigma_{tot}}\frac{d\sigma^{h}}{dz}$  & ${\rm ALEPH}$  & 91.20 & [0.047, 0.67]  & 23  & \cite{ALEPH:1994cbg}\\
$\frac{1}{\sigma_{tot}}\frac{d\sigma^{h}}{dp_{h}}$  & ${\rm DELPHI}$  & 91.20 & [0.023, 0.70]  & 21  & \cite{DELPHI:1998cgx}\\
$\frac{1}{\sigma_{tot}}\frac{d\sigma^{h}}{dp_{h}}$  & ${\rm OPAL}$  & 91.20 & [0.045, 0.75]  & 24  & \cite{OPAL:1994zan}   \\
$\frac{1}{\sigma_{tot}}\frac{d\sigma^{h}}{dz}$  & ${\rm SLD}$  & 91.20 & [0.025, 0.84]  & 34  &  \cite{SLD:2003ogn}  \\
\hline 
Total& & & & 216 &\\
\hline
\end{tabular}
}
\end{center}
\label{experiments}
\end{table*}

The partial $\chi^2$ values of the fit are given in Tab.~\ref{chi2Fit}, and the fitted parameters in Tab.~\ref{parFit}.

\begin{table}[htp]
 \caption{Partial $\chi^2$ per number of data points for each data set, correlated $\chi^2$, log-penalty term
 (arising from the treatment of the systematic uncertainties in \xfitter), and total $\chi^2/{\rm ndf}$, for the fits
 with \PB .}
\vspace*{-0.5cm}  \begin{center}
{
    \begin{tabular}{l  | l }
  Dataset     & PB-NLO     \\ \hline
  BELLE 2020 & 19 / 28  \\ 
  BABAR & 21 / 37  \\ 
  TASSO $\sqrts= 12$~\GeV & 1.3 / 4  \\ 
  TASSO $\sqrts= 14$~\GeV & 11 / 9  \\ 
  TASSO $\sqrts= 22$~\GeV & 5.6 / 8 \\ 
  TPC & 6.8 / 13  \\ 
  TASSO  $\sqrts= 34$~\GeV & 7.4 / 9  \\ 
  TASSO $\sqrts= 44$~\GeV & 16 / 6 \\ 
  ALEPH & 17 / 23 \\ 
  DELPHI & 42 / 21  \\ 
  OPAL  & 34 / 24  \\ 
  SLD  & 54 / 34  \\ \hline
  Correlated $\chi^2$  & 6.11  \\ 
  Log penalty $\chi^2$  & +6.2 \\ \hline 
  Total $\chi^2/{\rm ndf}$   & 249 / 205 \\ 
  $\chi^2$ $p$-value  & 0.02  \\ 
    \end{tabular}
  }
  \end{center}
\vspace*{-0.5cm} \label{chi2Fit}
\end{table}

\begin{table}[htp]
 \caption{Fitted parameters of Eq.~\eqref{eq:ff-param} at $Q_0^2=1.9~\GeV^2$ with their Hessian
 uncertainties. Parameters without uncertainty are fixed.
 Isospin symmetry, Eq.~\eqref{eq:assumm}, gives $D_u=D_{\bar d}$ and $D_{\bar u}=D_d$, so that $u^+=d^+$.}
\begin{center}
\begin{tabular}{ l l l l l l} 
 & $N_i$ & $\alpha_i$ & $\beta_i$ & $\gamma_i$ & $\delta_i$ \\ \hline
 \vspace*{0.2cm} 
$g$        &$0.713^{+0.022}_{-0.019}$& $2.04^{+0.30}_{-0.33}$& $8.21^{+0.75}_{-0.80}$ &0 & 0 \\ 
\vspace*{0.2cm} 
$u^+$ & $1.536^{+0.037}_{-0.041}$ & $-0.594^{+0.086}_{-0.086}$ &$1.102^{+0.048}_{-0.045}$ & $9.5^{+1.0}_{-1.1}$ &$2.87^{+0.16}_{-0.15}$\\
\vspace*{0.2cm} 
$s^+$ & $0.135^{+0.031}_{-0.047}$ & $3.7^{+1.4}_{-2.1}$  & $85^{+22}_{-33}$&0 & 0 \\
\end{tabular}
\end{center}
\label{parFit}
\end{table}

\bibliographystyle{mybibstyle-new.bst}
\raggedright  
\providecommand{\href}[2]{#2}\begingroup\raggedright\endgroup

\end{document}